\documentclass[letter]{aa}
\usepackage{rotating} 
\usepackage[english]{babel}
\usepackage{setspace}
\usepackage{siunitx}
\usepackage[utf8]{inputenc}
\usepackage[T1]{fontenc}
\usepackage{graphicx}
\usepackage{wrapfig}
\usepackage{makecell}
\usepackage{booktabs}
\usepackage{placeins}     
\usepackage{txfonts}
\usepackage{amsmath}
\usepackage{float}
\usepackage{natbib}
\usepackage{graphicx}
\usepackage{enumitem}
\usepackage{dblfloatfix}
\usepackage{txfonts}
\usepackage{subcaption}
\usepackage{textcomp}
\usepackage{multirow}
\usepackage{caption}
\usepackage{tabularx}
\usepackage{amsmath}
\usepackage{float}
\usepackage{tikz}
\usepackage{subcaption}
\usetikzlibrary{positioning,arrows.meta}

 \usepackage[table,xcdraw]{xcolor}
\usepackage[colorlinks=true, linkcolor=blue, citecolor=blue, urlcolor=blue]{hyperref}
\begin{document}

\title{A Roman view of a diffuse dwarf galaxy in the Fornax A field}
\subtitle{Brokkr (FDSLSB74), an almost-dark galaxy candidate}

\author{Hareesh\,Thuruthipilly\inst{1,2}\corrauth{hareesh.thuruthipilly@uva.es}
\and Krzysztof\,Lisiecki\inst{1,2, \ref{ncbj}}
\and Rodrigo\,Carvajal\inst{1,2}
\and Fernando\,Buitrago\inst{1,2}
}
\institute{Departamento de Física Teórica, Atómica y Óptica, Universidad de Valladolid, 47011 Valladolid, Spain
\and Laboratory for Disruptive Interdisciplinary Science (LaDIS), Universidad de Valladolid, 47011 Valladolid, Spain
\and  National Centre for Nuclear Research, Pasteura 7, 093, Warsaw, Poland\label{ncbj}
}
\date{Received [date]; accepted [date]}

\abstract
{Deep imaging of the nearby Universe has revealed extremely diffuse galaxies with very low stellar surface densities, including the so-called almost-dark galaxies (ADGs).}
{We investigate the nature of Brokkr (FDSLSB74), a very diffuse galaxy identified in Roman First Images of the Fornax A field, and explore the capability of Roman to study such faint systems.}
{We combine Roman imaging with $gri$ data from the Fornax Deep Survey (FDS). We derive structural parameters from S\'ersic fits and stellar masses from spectral energy distribution fitting, assuming a distance of 20~Mpc. We also search for globular cluster (GC) candidates and measure surface brightness fluctuations (SBF).}
{Brokkr has a central $r$-band surface brightness of 26.0~mag\,arcsec$^{-2}$ and a S\'ersic index of $n\simeq0.4$. Its stellar mass and circularised effective radius are 	$\sim1.5\times10^{7}\,{\rm M}_\odot$ and 1.2~kpc. It is 2.2 times larger than the median FDS dwarf of the same stellar mass, and its shallow surface density profile is similar to those of known ADGs, with values comparable to those of Nube. The spatial resolution of Roman allows us to identify two compact GC candidates and to detect SBF. The SBF distances range from about 19 to 32~Mpc depending on the assumed stellar population, with an old, metal-poor population placing Brokkr at the distance of Fornax~A.}
{Brokkr is a promising ADG candidate whose structural properties are consistent with the possibility that ADGs populate the diffuse tail of the dwarf galaxy distribution.  Even with commissioning data, Roman can reveal the diffuse nature of catalogued galaxies, identify their GC candidates, and detect the SBF needed to estimate their distances.}
\maketitle
\nolinenumbers

\section{Introduction}

Recent deep imaging surveys have started to reveal extremely diffuse systems, including the so-called almost-dark galaxies (ADGs). Although no strict definition has been established, these galaxies are generally characterised by exceptionally faint central surface brightnesses \citep[$\mu_{0,r} \gtrsim 26$\,mag\,arcsec$^{-2}$;][]{Montes_2024}. Recently reported ADG candidates occupy the dwarf galaxy mass regime, with stellar masses of $10^6$--$10^7$\,M$_\odot$ and effective radii of around 1\,kpc \citep{Roman_2021,Le_2026A,Le_2026,Mitra_2026}. Even among ADGs, two particularly striking examples are Nube, with a stellar mass of approximately $4\times10^8$\,M$_\odot$ and an effective radius of 6.9\,kpc \citep{Montes_2024}, and AD~7, with a stellar mass of $\sim1.2\times10^7$\,M$_\odot$ and an effective radius of approximately 5\,kpc \citep{Le_2026}. Understanding how galaxies develop and sustain such extended stellar distributions at low stellar masses can provide important insights into the physical processes governing dwarf galaxy formation and evolution.

The high sensitivity and spatial resolution of the Nancy Grace Roman Space Telescope \citep[hereafter Roman;][]{Spergel_2015}, together with its infrared coverage and wide field of view, offer new opportunities to study these systems.
In this Letter, we examine an exceptionally diffuse galaxy, hereafter Brokkr, independently identified through visual inspection of Roman First Images of the Fornax\,A field. 
Using Roman and complementary imaging from the Fornax Deep Survey \citep[FDS;][]{Venhola_2018}, we investigate its morphology, quantify its deviation from the stellar mass--size relation of ordinary dwarf galaxies, and compare its radial stellar mass distribution with those of known ADGs. We also exploit Roman's high spatial resolution to search for globular cluster (GC) candidates and explore whether surface brightness fluctuations (SBF) can constrain the distance to such an extremely faint system.

\section{Observations and candidate identification}

\subsection{Imaging data}

The Roman observations of NGC\,1316 (Fornax\,A) were obtained on 10--11 November 2026 during commissioning (programme 1060, CAR-169.2).\footnote{\url{https://roman-docs.stsci.edu/roman-news-hub/roman-commissioning-datasets/image-mosaics-datasets}.} We use Wide Field Instrument mosaics in the F062, F146, F158, and F213 filters, sampled at $0.055''$\,pix$^{-1}$, together with FDS $gri$ imaging \citep{Venhola_2018} sampled at $0.2''$\,pix$^{-1}$. The Roman $3\sigma$ limiting surface brightnesses, measured within $10''\times10''$ boxes, are 31.6, 30.6, 30.6, and 29.9\,mag\,arcsec$^{-2}$ in F062, F146, F158, and F213, respectively. The corresponding measured limiting surface brightnesses of the FDS images are 29.9, 29.1, and 28.3 mag\,arcsec$^{-2}$ in the $g$, $r$, and $i$ bands, respectively, consistent with values reported in \citet{Venhola_2022}. The measured PSF FWHMs are $0\farcs17$, $0\farcs19$, $0\farcs19$, and $0\farcs20$ in the Roman F062, F146, F158, and F213 mosaics, respectively, and $1\farcs00$, $0\farcs80$, and $0\farcs85$ in the FDS $g$, $r$, and $i$ bands, respectively. The FDS values are consistent with the survey seeing reported by \citet{Venhola_2018}.

\subsection{Identification of Brokkr}
\begin{figure}[t]
    \centering
    \includegraphics[width=0.5\textwidth]{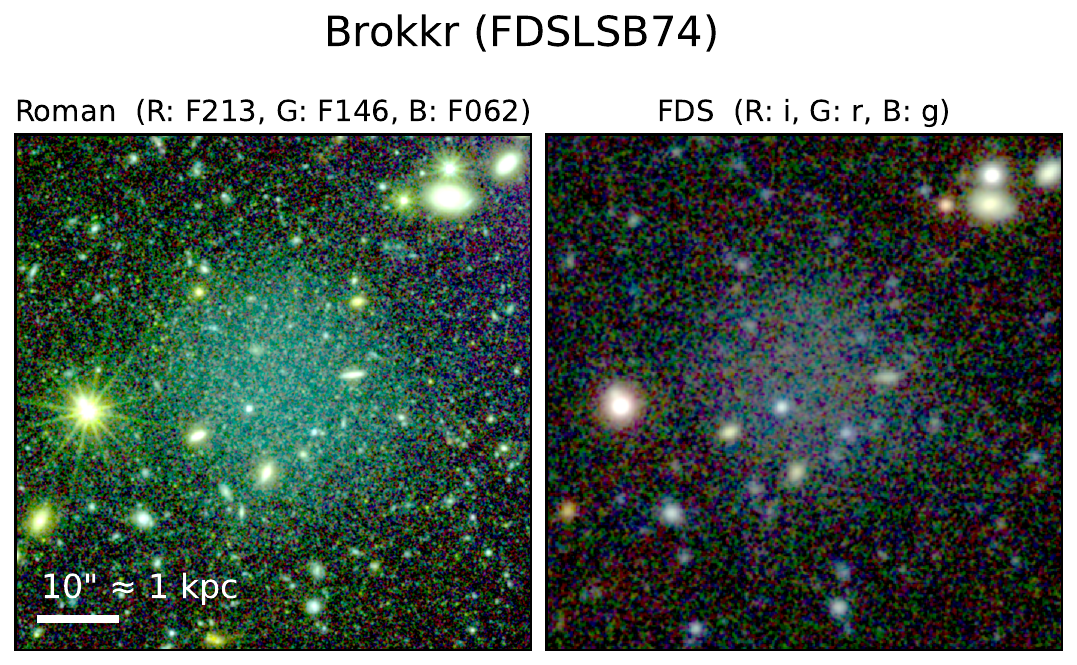}
    \caption{Colour composite images of Brokkr (FDSLSB74). \textit{Left:} \textit{Roman} image, with F213, F146 and F062 shown in red, green and blue, respectively. \textit{Right:} FDS image of the same field, with the $i$, $r$ and $g$ bands shown in red, green and blue. Each band is scaled by its own sky noise and displayed with an asinh stretch. The scale bar in the left panel corresponds to $10''$ ($\approx 1$ kpc at the assumed distance of 20 Mpc).}
    \label{fig:brokkr_rgb}
\end{figure}

During visual inspection of the Roman mosaics, we independently identified a nearly round galaxy with a diffuse light distribution (Fig.~\ref{fig:brokkr_rgb}), previously catalogued as FDSLSB74 \citep{Venhola_2022, Paudel_2023}. We refer to this galaxy as Brokkr\footnote{A dwarf smith in Norse mythology who forged Thor's hammer} and investigate its structural and stellar-population properties. Given its proximity to NGC\,1316 (Fornax\,A), we adopt the same distance of 20~Mpc \citep{Newman_2026}, implying a projected separation of $\sim140$~kpc, although their physical association needs to be independently confirmed. At this distance, $1''$ corresponds to approximately 97~pc. We also identified other low-surface-brightness (LSB) galaxy candidates listed in the catalogues of \citet{Venhola_2018, Venhola_2022}, \citet{Tanoglidis_2021}, or \citet{Thuruthipilly_2024} (Fig.~\ref{fig:mosaic}; Appendix~\ref{app:other_sources}). We focus on Brokkr because it is the most diffuse of these candidates.

\section{Photometric analysis}

We construct sky-subtracted Roman mosaics centred on Brokkr and identify contaminating sources using MTOBJECTS \citep[MTO;][]{Teeninga_2016_MTO}. The resulting source masks are also reprojected onto the FDS images. Details of the background subtraction and masking procedures are provided in Appendix~\ref{app:photometry}.

We perform two independent multi-band single-component S\'ersic fits to the FDS and Roman images using \texttt{galfitm} \citep{Peng_2010, Barden_2012, Hausser_2013}. Within each fit, the galaxy centre, S\'ersic index ($n$), projected axis ratio ($q$), and position angle are tied across bands, while the total magnitudes and effective radii vary independently. We adopt the circularised effective radius, $R_{\rm e}=a_{\rm e}\sqrt{q}$, where $a_{\rm e}$ is the semi-major-axis effective radius. For comparisons with the literature, we use the FDS $r$-band circularised effective radius unless otherwise stated. Magnitudes are expressed in the AB system and corrected for Galactic extinction.

Prior to aperture photometry, all seven bands are convolved to match the PSF of the FDS $g$ band (${\rm FWHM}=1\farcs00$). Using the geometry derived from the S\'ersic fits, we measure integrated aperture fluxes and radial surface brightness profiles. Details of the PSF matching and photometric uncertainty estimation are provided in Appendix~\ref{app:photometry}.

We adopt a fixed metallicity of $Z=0.0004$ for the SED fitting, which is the closest of the three values tested ($Z=0.0004$, 0.004, and 0.008) to that expected from the stellar mass--metallicity relation of dwarf galaxies \citep{Kirby_2013}. The effect of this choice on the inferred stellar mass is discussed in Appendix~\ref{app:CIGALE}. To derive the radial stellar mass surface density profile, we perform SED fitting in elliptical annuli of width $0.1R_{\rm e}$ ($\sim1\farcs3$) and divide the inferred stellar mass in each annulus by its projected physical area.
We quantify the overall diffuseness of Brokkr using the characteristic stellar mass surface density, $\bar{\Sigma}_{\rm e}=M_\star/(2\pi R_{\rm e}^2)$, where $M_\star$ is the total stellar mass. This quantity provides a proxy for the mean stellar mass surface density within $R_{\rm e}$, assuming that the stellar half-mass and optical half-light radii are comparable.

\section{Results}

\subsection{Morphology and structural properties}

The structural and photometric properties of Brokkr are summarised in Table \ref{tab:brakr}. The FDS $gri$-band and Roman F062, F146, F158, and F213 images, together with their best-fitting S\'ersic models and residuals, are shown in Fig. \ref{fig:galfitm_fits}. The FDS and Roman fits yield consistent S\'ersic indices ($n=0.44$ and 0.42, respectively) and effective radii ($R_{\rm e}\simeq1.2$~kpc), indicating a shallow and extended light distribution across optical and near-infrared wavelengths. Brokkr exhibits a nearly circular morphology and a central $r$-band surface brightness of $\mu_{0,r}=26.00$ mag arcsec$^{-2}$. Its low characteristic stellar mass surface density, $\bar{\Sigma}_{\rm e} \simeq 1.6 \, M_{\odot}$ pc$^{-2}$, is comparable to that of the previously reported ADGs, such as Nube \citep{Montes_2024, Le_2026,Mitra_2026}.

\begin{table*}[t]
\centering
\caption{Structural and photometric properties of Brokkr (FDSLSB74).}
\label{tab:brakr}
\setlength{\tabcolsep}{4.5pt}
\renewcommand{\arraystretch}{1.2}
\begin{tabular}{lcccccccccccccccc}
\hline\hline
 & \multicolumn{9}{c}{Structural parameters} & \multicolumn{7}{c}{Total magnitudes (AB)} \\
\cline{2-10}\cline{11-17}
Survey & $n$ & $q$ & PA & $a_{\rm e}$ & $R_{\rm e}$ & $\mu_{0,g}$ & $\bar{\mu}_{{\rm e},g}$ & $\mu_{0,r}$ & $\bar{\mu}_{{\rm e},r}$ & $g$ & $r$ & $i$ & F062 & F146 & F158 & F213 \\
 & & & [deg] & [$''$] & [kpc] & \multicolumn{4}{c}{[mag\,arcsec$^{-2}$]} & \multicolumn{7}{c}{[mag]} \\
\hline
FDS   & 0.44 & 0.94 & 95 & 13.06 & 1.23 & 26.49 & 26.77 & 26.00 & 26.28 & 19.26 & 18.77 & 18.35 & -- & -- & -- & -- \\
Roman & 0.42 & 0.99 & 46 & 12.91 & 1.25 & -- & -- & -- & -- & -- & -- & -- & 18.79 & 18.27 & 18.14 & 18.36 \\
\hline
\multicolumn{10}{l}{RA, Dec (J2000) [deg]: $(50.73951,\,-36.82004)$} &
\multicolumn{7}{l}{$\log(M_\star/{\rm M}_\odot)=7.18\pm0.08$} \\
\multicolumn{10}{l}{Adopted distance: 20\,Mpc \citep{Newman_2026}} &
\multicolumn{7}{l}{$\bar{\Sigma}_{\rm e}\simeq1.6\,{\rm M}_\odot\,{\rm pc}^{-2}$} \\
\hline
\end{tabular}
\tablefoot{Sizes refer to the FDS $r$ and Roman F062 bands. Circularised effective radii are calculated as $R_{\rm e}=a_{\rm e}\sqrt{q}$ and converted to physical units assuming a distance of 20 Mpc. $\mu_0$ and $\bar{\mu}_{\rm e}$ are the central and mean effective surface brightnesses from the single-S\'ersic fits. Magnitudes and surface brightnesses are corrected for Galactic extinction ($E(B-V)=0.024$). We estimate stellar mass from SED fitting at $Z=0.0004$ using photometry matched to the FDS $g$-band PSF and scaled from $2R_{\rm e}$ to the total using the S\'ersic light fraction. The position angle is poorly constrained owing to the nearly circular morphology of Brokkr.}
\end{table*}

We identify two GC candidates at projected distances of $\approx0.4$~kpc (GC1) and $\approx3.7$~kpc (GC2) from the centre of Brokkr (Appendix~\ref{app:gc}). Applying the same selection to the surrounding field yields an expected contamination of $\approx0.25$ sources within $3.1\,R_{\rm e}$. Assuming Poisson statistics, the probability of finding two or more unrelated sources satisfying these selection criteria within this region is approximately 2.6\%. If both candidates constitute the entire GC population of Brokkr, the GC abundance--halo mass relation \citep{Burkert_2020} suggests a halo mass of $\sim10^{10}\,M_\odot$, typical of dwarfs of similar stellar mass \citep{Read_2017, Forbes_2018}. This estimate remains tentative owing to uncertain membership, completeness, and intrinsic scatter \citep{Forbes_2024}.
At the adopted distance, the candidates have $M_V\approx-9.0$ and $-8.8$, approximately 1.3--1.5~mag brighter than the typical peak of the GC luminosity function ($M_V\approx-7.5$). Their luminosities are comparable to those reported for the unusually bright GCs of NGC~1052-DF2 and DF4 \citep{Shen_2021}, although those of DF2 depend on its debated distance \citep{Fahrion_2025}. Spectroscopic follow-up is needed to establish whether either candidate is associated with Brokkr.

We also detect SBF in F146 and F158 (Appendix~\ref{app:sbf}). The inferred distances are $19.3\pm1.8$, $25.0\pm3.2$, and $31.6\pm3.1$~Mpc for $Z=0.0004$, $0.004$, and $0.008$, respectively. The reference stellar population yields a distance consistent with that of Fornax~A, while the formally best-fitting SED model ($Z=0.004$) remains compatible within $1.6\sigma$. However, given the uncertainties in the stellar population and SBF calibration, these measurements cannot independently establish the association of Brokkr with NGC~1316.

\begin{figure}[t]
\centering
\includegraphics[width=\linewidth]{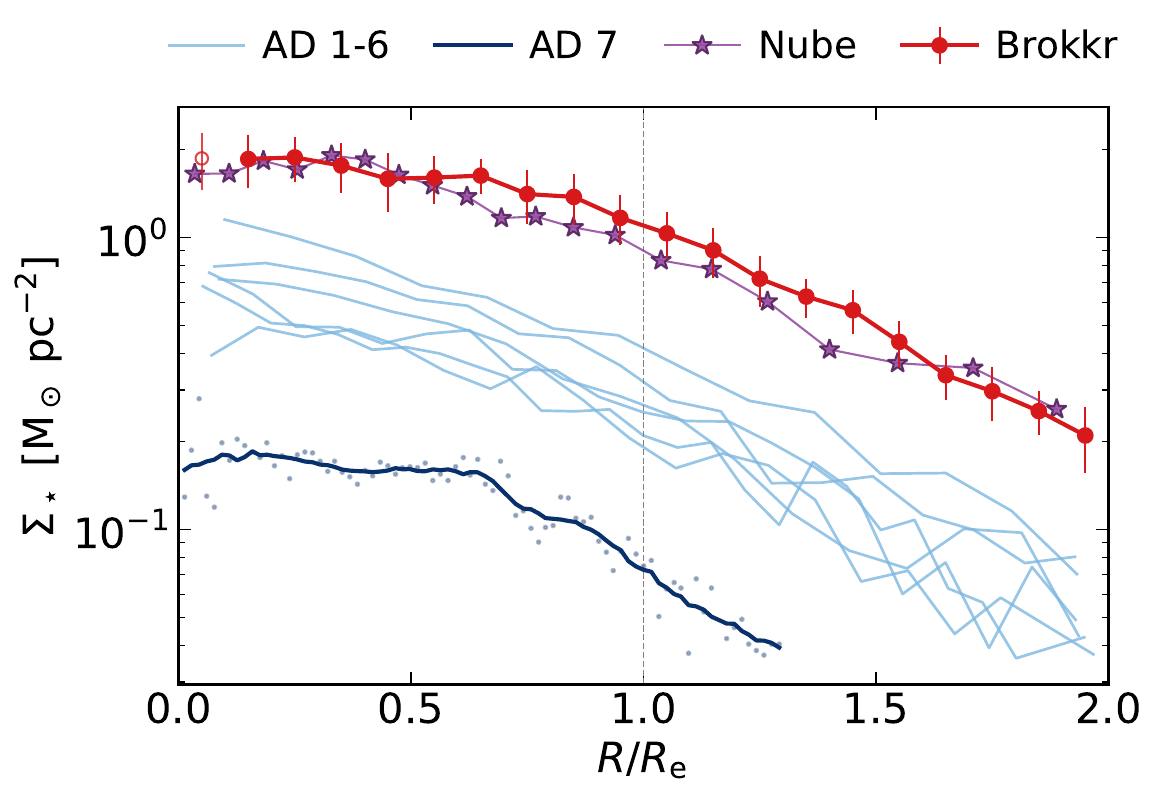}
\caption{Projected stellar mass surface density profiles of Brokkr (red), AD~1--6 (light blue), and AD~7 (dark blue; the curve is a running mean of nine measurements, and the small points are the individual measurements) from \citet{Le_2026}, together with Nube \citep[purple stars;][]{Montes_2024}. Radii are normalised by the effective radius, and the vertical dashed line marks $R/R_{\rm e}=1$.  Open circles indicate the Brokkr measurements at radii smaller than 1.5\arcsec, which are affected by the FDS seeing.
}
\label{fig:ad_profiles}
\end{figure}

The projected stellar mass surface density profile of Brokkr and those of AD~1--7 \citep{Le_2026} and Nube \citep{Montes_2024} are shown in Figure~\ref{fig:ad_profiles}. Brokkr exhibits a relatively flat inner stellar mass distribution, followed by a decline beyond the effective radius, consistent with its low S\'ersic index. Its stellar surface density is similar to that of Nube over the measured radial extent, whereas AD~1--7 have lower surface densities.

\begin{figure}[t]
\centering
    \includegraphics[width=\linewidth]{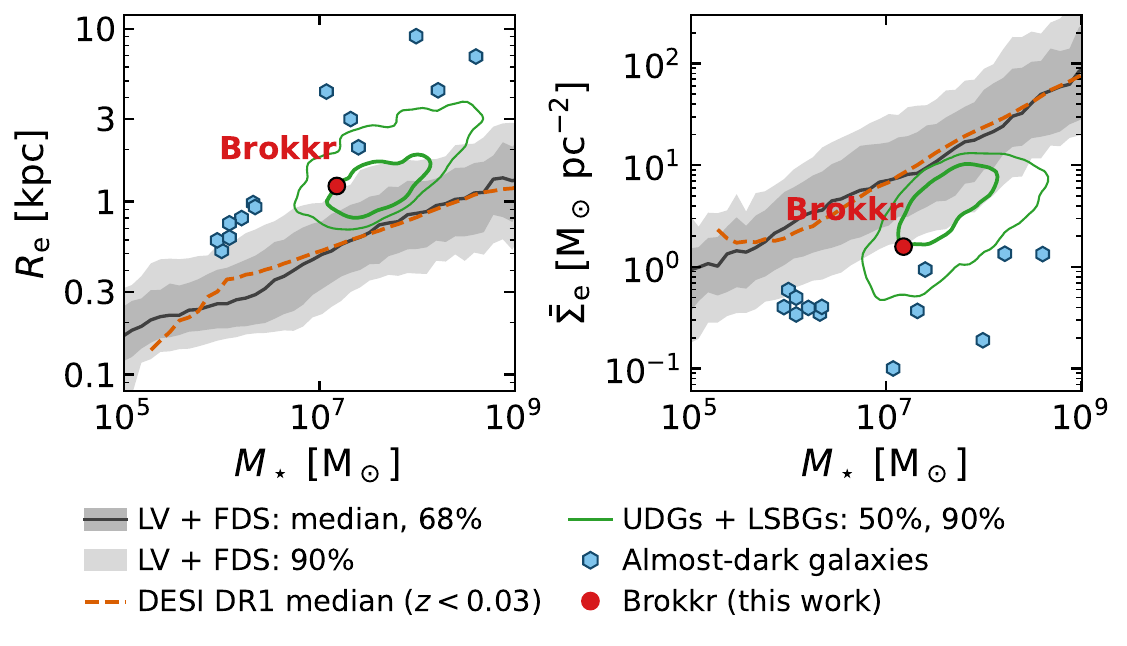}
\caption{Stellar mass--size (left) and mass--surface density (right) relations. Black curve and grey regions: median, 68\%, and 90\% ranges of Local Volume and FDS dwarfs \citep{Pace_2025, Venhola_2018, Venhola_2022}. The orange dashed curve shows the DESI DR1 dwarf median \citep{Siudek_2024}. Green contours: 50\% and 90\% of 1674 UDGs and LSBGs \citep{Leisman_2017, Marleau_2021, LaMarca_2022, Bautista_2023}. Blue hexagons: ADGs \citep{Leisman_2021, Gray_2023, Montes_2024, Tang_2025, Le_2026, Le_2026A}. Red circle: Brokkr.}
\label{fig:mass_scaling_relations}
\end{figure}

The stellar mass--size and stellar mass--surface density relations for dwarf galaxies from the FDS\footnote{For the FDS dwarfs \citep{Venhola_2018, Venhola_2022}, we estimate stellar masses from their $g-r$ colours and $r$-band magnitudes using the colour-dependent mass-to-light ratio relation of \citet{Roediger_2015}.} and the Local Volume Database \citep{Pace_2025}, together with ADG candidates from the literature \citep{Montes_2024, Le_2026, Le_2026A, Tang_2025, Leisman_2021, Gray_2023}, are shown in Figure~\ref{fig:mass_scaling_relations}. For comparison, we also show the DESI DR1 dwarf galaxies at $z<0.03$ \citep{Siudek_2024} and literature samples of UDGs and LSBGs \citep{Bautista_2023, Marleau_2021, LaMarca_2022, Leisman_2017}.

At the assumed distance of 20~Mpc and reference metallicity of $Z=0.0004$, Brokkr has a stellar mass of $\log(M_\star/{\rm M}_\odot)=7.18\pm0.08$ and a circularised effective radius of 1.2~kpc. The quoted mass uncertainty excludes systematic uncertainties associated with the adopted metallicity (Appendix~\ref{app:CIGALE}). Applying the same colour-based method used for the FDS dwarfs yields $\log(M_\star/{\rm M}_\odot)=6.96$, which is 0.22~dex lower than the SED-based estimate. Using the SED-based mass, Brokkr is 0.34~dex (a factor of 2.2) larger than the median FDS dwarf of similar stellar mass. We quantify size deviations as $\Delta\log R_{\rm e}=\log R_{\rm e}-\log R_{\rm e,med}(M_\star)$, where $R_{\rm e,med}$ is the median effective radius at a given stellar mass for each comparison sample. The resulting size residual of Brokkr exceeds those of 95.5\%, 95.5\%, and 91.6\% of the FDS \citep{Venhola_2018, Venhola_2022}, Local Volume \cite{Pace_2025}, and DESI dwarfs \citep{Siudek_2024}, respectively.

Such large sizes at fixed stellar mass, together with low stellar surface densities, are characteristic of most ADGs. At a given stellar mass, the previously reported ADGs are larger than about 89\% of the FDS and Local Volume dwarfs, with most being larger than 95\% of these dwarfs. Brokkr is 2.2 times larger than typical dwarfs of the same stellar mass, placing it at the lower end of the range covered by ADGs (about 2--8 times). Since $\bar{\Sigma}_{\rm e}\propto M_\star/R_{\rm e}^{2}$, its large size is also reflected in its mean stellar mass surface density within the effective radius of about 1.6~${\rm M}_\odot$~pc$^{-2}$, approximately five times lower than that of typical dwarfs of comparable stellar mass. Brokkr thus lies between typical dwarf galaxies and most previously reported ADGs in both scaling relations, and has a surface density approaching that of Nube. Brokkr may therefore bridge these populations, suggesting that ADGs populate the diffuse tail of the dwarf galaxy distribution similar to UDGs. This continuity could arise from variations in the efficiency of processes such as high halo spin, stellar feedback, and tidal interactions \citep{Amorisco_2016, DiCintio_2017, Carleton_2019}.

Several Local Volume dwarfs that are more extended than Brokkr relative to the median stellar mass--size relation exhibit signatures of tidal interaction \citep{Ji_2021}. Brokkr, however, appears nearly circular and symmetric, with no obvious tidal features. However, a tidal origin remains possible given its projected proximity to NGC\,1316 ($\sim140$~kpc) which is surrounded by extended tidal debris \citep{Iodice_2017}.
Tidal interactions can expand pre-existing dwarfs \citep{Carleton_2019} or form new systems from tidal debris \citep{Roman_2021b}. The latter scenario predicts an elevated metallicity at fixed stellar mass \citep{Duc_1998}, which our broad-band photometry cannot constrain owing to the age--metallicity degeneracy. Alternative mechanisms include baryonic feedback \citep{DiCintio_2017} and formation within a high-angular-momentum dark matter halo \citep{Amorisco_2016}. Independent measurements of distance, metallicity, and kinematics could help distinguish between these scenarios.

\section{Discussion and conclusions}

We present a detailed characterisation of Brokkr (FDSLSB74), an exceptionally diffuse galaxy independently identified through visual inspection of Roman First Images of the Fornax\,A field. At the assumed distance of 20\,Mpc, it has a stellar mass of approximately $1.5\times10^7$\,M$_\odot$ and a circularised effective radius of 1.2\,kpc. Its low stellar surface density and shallow radial stellar mass distribution resemble those of the previously reported ADGs, and suggest that it may bridge ordinary dwarfs, LSBGs, UDGs, and ADGs such as Nube. However, its physical size and stellar mass depend on the assumed distance, and its stellar mass further depends on the adopted stellar population model and metallicity.

Brokkr illustrates the potential of Roman for LSB science. Although it was previously catalogued as an LSB dwarf galaxy, the Roman images reveal its extremely diffuse nature, trace its stellar light from the optical to the near-infrared, and separate compact sources from the underlying galaxy. Among these sources, we identify two globular cluster candidates. A first SBF measurement from the F146 and F158 images, broadly following the methodology of \citet{Tang_2026} and using calibrations based on \citet{Greco_2021}, yield a distance of $19.3\pm1.8$~Mpc for $Z=0.0004$, increasing to approximately 32~Mpc for $Z=0.008$. It therefore does not yet provide an independent constraint on the distance. 

However, these results are based on commissioning data alone. Roman's combination of a wide field of view, high spatial resolution, and near-infrared sensitivity will allow such studies to be extended from individual objects to large samples over a range of environments. This will make it possible to establish how common these extremely diffuse galaxies are. Roman may also help to constrain their distances through SBF, provided that the stellar population is independently constrained, while kinematic and metallicity measurements from follow-up observations will be needed to constrain their formation.

\begin{acknowledgements}
We acknowledge support from the GEELSBE2 project with reference PID2023-150393NB-I00 funded by MCIU\slash{}AEI\slash{}10.13039\slash{}501100011033 and the FSE+, and also the Consolidaci\'on Investigadora IGADLE project with reference CNS2024-154572. We also gratefully acknowledge financial support of the Department of Education, Junta de Castilla y Le\'on and FEDER Funds (Reference: CLU-2023-1-05).
This research was funded in whole or in part by the National Science Center, Poland via Preludium grant no. 2023/49/N/ST9/00746.
\end{acknowledgements}

\bibliographystyle{aa}
\bibliography{ref}

@ARTICLE{Venhola_2022,
       author = {{Venhola}, Aku and {Peletier}, Reynier F. and {Salo}, Heikki and {Laurikainen}, Eija and {Janz}, Joachim and {Haigh}, Caroline and {Wilkinson}, Michael H.~F. and {Iodice}, Enrichetta and {Hilker}, Michael and {Mieske}, Steffen and et al.},
        title = "{The Fornax Deep Survey with the VST. XII. Low surface brightness dwarf galaxies in the Fornax cluster}",
      journal = {\aap},
         year = 2022,
        month = jun,
       volume = {662},
          eid = {A43},
        pages = {A43},
          doi = {10.1051/0004-6361/202141756},
       adsurl = {https://scixplorer.org/abs/2022A&A...662A..43V}
}

@ARTICLE{Venhola_2018,
       author = {{Venhola}, Aku and {Peletier}, Reynier and {Laurikainen}, Eija and {Salo}, Heikki and {Iodice}, Enrichetta and {Mieske}, Steffen and {Hilker}, Michael and {Wittmann}, Carolin and {Lisker}, Thorsten and {Paolillo}, Maurizio and et al.},
        title = "{The Fornax Deep Survey with the VST. IV. A size and magnitude limited catalog of dwarf galaxies in the area of the Fornax cluster}",
      journal = {\aap},
         year = 2018,
        month = dec,
       volume = {620},
          eid = {A165},
        pages = {A165},
          doi = {10.1051/0004-6361/201833933},
archivePrefix = {arXiv},
       eprint = {1810.00550},
 primaryClass = {astro-ph.GA},
       adsurl = {https://scixplorer.org/abs/2018A&A...620A.165V}
}

@ARTICLE{Tanoglidis_2021,
       author = {{Tanoglidis}, D. and {Drlica-Wagner}, A. and {Wei}, K. and {Li}, T.~S. and {S{\'a}nchez}, J. and {Zhang}, Y. and {Peter}, A.~H.~G. and {Feldmeier-Krause}, A. and {Prat}, J. and {Casey}, K. and et al.},
        title = "{Shadows in the Dark: Low-surface-brightness Galaxies Discovered in the Dark Energy Survey}",
      journal = {\apjs},
         year = 2021,
        month = feb,
       volume = {252},
       number = {2},
          eid = {18},
        pages = {18},
          doi = {10.3847/1538-4365/abca89},
archivePrefix = {arXiv},
       eprint = {2006.04294},
 primaryClass = {astro-ph.GA},
       adsurl = {https://scixplorer.org/abs/2021ApJS..252...18T}
}

@ARTICLE{Thuruthipilly_2024,
       author = {{Thuruthipilly}, H. and {Junais} and {Pollo}, A. and {Sureshkumar}, U. and {Grespan}, M. and {Sawant}, P. and {Ma{\l}ek}, K. and {Zadrozny}, A.},
        title = "{Shedding light on low-surface-brightness galaxies in dark energy surveys with transformer models}",
      journal = {\aap},
         year = 2024,
        month = feb,
       volume = {682},
          eid = {A4},
        pages = {A4},
          doi = {10.1051/0004-6361/202347649},
archivePrefix = {arXiv},
       eprint = {2310.13543},
 primaryClass = {astro-ph.GA},
       adsurl = {https://scixplorer.org/abs/2024A&A...682A...4T}
}

@ARTICLE{Paudel_2023,
       author = {{Paudel}, Sanjaya and {Yoon}, Suk-Jin and {Yoo}, Jaewon and {Smith}, Rory and {Chhatkuli}, Daya Nidhi and {Kumar Bachchan}, Rajesh and {Aryal}, Binil and {Adhikari}, Binod and {Adhikari}, Namuna and {Sedain}, Amrit and et al.},
        title = "{An Extensive Catalog of Early-type Dwarf Galaxies in the Local Universe: Morphology and Environment}",
      journal = {\apjs},
         year = 2023,
        month = apr,
       volume = {265},
       number = {2},
          eid = {57},
        pages = {57},
          doi = {10.3847/1538-4365/acbfa7},
archivePrefix = {arXiv},
       eprint = {2303.14886},
 primaryClass = {astro-ph.GA},
       adsurl = {https://scixplorer.org/abs/2023ApJS..265...57P}
}

@ARTICLE{Newman_2026,
       author = {{Newman}, Max J.~B. and {Larison}, Conor and {Jha}, Saurabh W. and {McQuinn}, Kristen B.~W. and {Skillman}, Evan D. and {Dolphin}, Andrew E. and {Dai}, Mi and {Howell}, D. Andrew and {McCully}, Curtis and {Bostroem}, K. Azalee and et al.},
        title = "{Tip of the Red Giant Branch Distances to NGC 1316, NGC 1380, NGC 1404, and NGC 4457: A Pilot Study of a Parallel Distance Ladder Using Type Ia Supernovae in Early-type Host Galaxies}",
      journal = {\apj},
         year = 2026,
        month = aug,
       volume = {1006},
       number = {2},
          eid = {178},
        pages = {178},
          doi = {10.3847/1538-4357/ae8090},
archivePrefix = {arXiv},
       eprint = {2508.20023},
 primaryClass = {astro-ph.CO},
       adsurl = {https://scixplorer.org/abs/2026ApJ..1006..178N}
}

@article{Teeninga_2016_MTO,
url = {https://doi.org/10.1515/mathm-2016-0006},
title = {Statistical attribute filtering to detect faint
extended astronomical sources},
title = {},
author = {Paul Teeninga and Ugo Moschini and Scott C. Trager and Michael H.F. Wilkinson},
volume = {1},
number = {1},
journal = {Mathematical Morphology - Theory and Applications},
doi = {doi:10.1515/mathm-2016-0006},
year = {2016},
lastchecked = {2026-12-21}
}

@ARTICLE{Hausser_2013,
       author = {{H{\"a}u{\ss}ler}, Boris and {Bamford}, Steven P. and {Vika}, Marina and {Rojas}, Alex L. and {Barden}, Marco and {Kelvin}, Lee S. and {Alpaslan}, Mehmet and {Robotham}, Aaron S.~G. and {Driver}, Simon P. and {Baldry}, I.~K. and {Brough}, Sarah and {Hopkins}, Andrew M. and {Liske}, Jochen and {Nichol}, Robert C. and {Popescu}, Cristina C. and {Tuffs}, Richard J.},
        title = "{MegaMorph - multiwavelength measurement of galaxy structure: complete S{\'e}rsic profile information from modern surveys}",
      journal = {\mnras},
         year = 2013,
        month = mar,
       volume = {430},
       number = {1},
        pages = {330-369},
          doi = {10.1093/mnras/sts633},
archivePrefix = {arXiv},
       eprint = {1212.3332},
 primaryClass = {astro-ph.CO},
       adsurl = {https://ui.adsabs.harvard.edu/abs/2013MNRAS.430..330H}
}

@ARTICLE{Barden_2012,
       author = {{Barden}, Marco and {H{\"a}u{\ss}ler}, Boris and {Peng}, Chien Y. and {McIntosh}, Daniel H. and {Guo}, Yicheng},
        title = "{GALAPAGOS: from pixels to parameters}",
      journal = {\mnras},
         year = 2012,
        month = may,
       volume = {422},
       number = {1},
        pages = {449-468},
          doi = {10.1111/j.1365-2966.2012.20619.x},
archivePrefix = {arXiv},
       eprint = {1203.1831},
 primaryClass = {astro-ph.IM},
       adsurl = {https://ui.adsabs.harvard.edu/abs/2012MNRAS.422..449B}
}

@ARTICLE{Peng_2010,
       author = {{Peng}, Chien Y. and {Ho}, Luis C. and {Impey}, Chris D. and {Rix}, Hans-Walter},
        title = "{Detailed Decomposition of Galaxy Images. II. Beyond Axisymmetric Models}",
      journal = {\aj},
         year = 2010,
        month = jun,
       volume = {139},
       number = {6},
        pages = {2097-2129},
          doi = {10.1088/0004-6256/139/6/2097},
archivePrefix = {arXiv},
       eprint = {0912.0731},
 primaryClass = {astro-ph.CO},
       adsurl = {https://scixplorer.org/abs/2010AJ....139.2097P}
}

@ARTICLE{Boquien20,
       author = {{Boquien}, M. and {Burgarella}, D. and {Roehlly}, Y. and {Buat}, V. and {Ciesla}, L. and {Corre}, D. and {Inoue}, A.~K. and {Salas}, H.},
        title = "{CIGALE: a python Code Investigating GALaxy Emission}",
      journal = {\aap},
         year = 2019,
        month = feb,
       volume = {622},
          eid = {A103},
        pages = {A103},
          doi = {10.1051/0004-6361/201834156},
archivePrefix = {arXiv},
       eprint = {1811.03094},
 primaryClass = {astro-ph.GA},
       adsurl = {https://ui.adsabs.harvard.edu/abs/2019A&A...622A.103B}
}

@ARTICLE{Pace_2025,
       author = {{Pace}, Andrew B},
        title = "{The Local Volume Database: a library of the observed properties of nearby dwarf galaxies and star clusters}",
      journal = {The Open Journal of Astrophysics},
         year = 2025,
        month = sep,
       volume = {8},
          eid = {142},
        pages = {142},
          doi = {10.33232/001c.144859},
archivePrefix = {arXiv},
       eprint = {2411.07424},
 primaryClass = {astro-ph.GA},
       adsurl = {https://scixplorer.org/abs/2025OJAp....8E.142P}
}

@ARTICLE{BC03,
       author = {{Bruzual}, G. and {Charlot}, S.},
        title = "{Stellar population synthesis at the resolution of 2003}",
      journal = {\mnras},
         year = 2003,
        month = oct,
       volume = {344},
       number = {4},
        pages = {1000-1028},
          doi = {10.1046/j.1365-8711.2003.06897.x},
archivePrefix = {arXiv},
       eprint = {astro-ph/0309134},
 primaryClass = {astro-ph},
       adsurl = {https://scixplorer.org/abs/2003MNRAS.344.1000B}
}

@ARTICLE{Junais23,
       author = {{Junais} and {Ma{\l}ek}, K. and {Boissier}, S. and {Pearson}, W.~J. and {Pollo}, A. and {Boselli}, A. and {Boquien}, M. and {Donevski}, D. and {Goto}, T. and {Hamed}, M. and et al.},
        title = "{Variation in optical and infrared properties of galaxies in relation to their surface brightness}",
      journal = {\aap},
         year = 2023,
        month = aug,
       volume = {676},
          eid = {A41},
        pages = {A41},
          doi = {10.1051/0004-6361/202346528},
archivePrefix = {arXiv},
       eprint = {2306.06454},
 primaryClass = {astro-ph.GA},
       adsurl = {https://scixplorer.org/abs/2023A&A...676A..41J}
}

@ARTICLE{Le_2026A,
       author = {{Le}, Minh Ngoc and {Trujillo}, Ignacio and {Guerra Arencibia}, Sergio and {Ruiz Cejudo}, Ignacio and {Junais} and {Montes}, Mireia and {Knapen}, Johan H. and {Ivezi{\'c}}, {\v{Z}}eljko and {Wilkinson}, Michael H.~F. and {Peletier}, Reynier and et al.},
        title = "{Serendipitous discovery of an almost-dark galaxy in the Virgo Cluster}",
      journal = {\aap},
         year = 2026,
        month = sep,
       volume = {713},
          eid = {L8},
        pages = {L8},
          doi = {10.1051/0004-6361/202661968},
archivePrefix = {arXiv},
       eprint = {2608.19326},
 primaryClass = {astro-ph.GA},
       adsurl = {https://scixplorer.org/abs/2026A&A...713L...8L}
}

@ARTICLE{Le_2026,
       author = {{Le}, Minh Ngoc and {Knapen}, Johan H. and {Ivezi{\'c}}, {\v{Z}}eljko and {Junais} and {Watkins}, Aaron and {Taranu}, Dan S. and {Duc}, Pierre-Alain and {Englert}, Anthony and {Nourbakhsh}, Erfan and {Tyson}, J. Anthony and et al.},
        title = "{Rubin LSST DP2 unveils almost-dark galaxies in the Virgo Cluster}",
      journal = {arXiv e-prints},
         year = 2026,
        month = sep,
          eid = {arXiv:2609.19246},
        pages = {arXiv:2609.19246},
          doi = {10.48550/arXiv.2609.19246},
archivePrefix = {arXiv},
       eprint = {2609.19246},
 primaryClass = {astro-ph.GA},
       adsurl = {https://scixplorer.org/abs/2026arXiv260919246L}
}

@ARTICLE{Mitra_2026,
       author = {{Mitra}, Dipanjan and {Saha}, Kanak and {Kaviraj}, Sugata and {Graham}, Alister W. and {Tacchella}, Sandro and {Demarco}, Ricardo and {Nguyen}, Dieu D. and {Saremi}, Elham and {hernandez toledo}, hector and {Benavides}, Jose and et al.},
        title = "{Rubin J122659.4+090236: An Extremely Low Surface Brightness Galaxy Candidate Discovered in the Rubin LSST Early Data Preview 2}",
      journal = {\apj},
         year = 2026,
        month = dec,
       volume = {1012},
       number = {2},
          eid = {266},
        pages = {266},
          doi = {10.3847/1538-4357/aeb7e0},
archivePrefix = {arXiv},
       eprint = {2609.04967},
 primaryClass = {astro-ph.GA},
       adsurl = {https://scixplorer.org/abs/2026ApJ..1012..266M}
}

@ARTICLE{Montes_2024,
       author = {{Montes}, Mireia and {Trujillo}, Ignacio and {Karunakaran}, Ananthan and {Infante-Sainz}, Ra{\'u}l and {Spekkens}, Kristine and {Golini}, Giulia and {Beasley}, Michael and {Cebri{\'a}n}, Maria and {Chamba}, Nushkia and {D'Onofrio}, Mauro and et al.},
        title = "{An almost dark galaxy with the mass of the Small Magellanic Cloud}",
      journal = {\aap},
         year = 2024,
        month = jan,
       volume = {681},
          eid = {A15},
        pages = {A15},
          doi = {10.1051/0004-6361/202347667},
archivePrefix = {arXiv},
       eprint = {2310.12231},
 primaryClass = {astro-ph.GA},
       adsurl = {https://scixplorer.org/abs/2024A&A...681A..15M}
}

@ARTICLE{Spergel_2015,
       author = {{Spergel}, D. and {Gehrels}, N. and {Baltay}, C. and {Bennett}, D. and {Breckinridge}, J. and {Donahue}, M. and {Dressler}, A. and {Gaudi}, B.~S. and {Greene}, T. and {Guyon}, O. and et al.},
        title = "{Wide-Field InfrarRed Survey Telescope-Astrophysics Focused Telescope Assets WFIRST-AFTA 2015 Report}",
      journal = {arXiv e-prints},
         year = 2015,
        month = mar,
          eid = {arXiv:1503.03757},
        pages = {arXiv:1503.03757},
          doi = {10.48550/arXiv.1503.03757},
archivePrefix = {arXiv},
       eprint = {1503.03757},
 primaryClass = {astro-ph.IM},
       adsurl = {https://scixplorer.org/abs/2015arXiv150303757S}
}

@ARTICLE{Roman_2021,
       author = {{Rom{\'a}n}, Javier and {Castilla}, Aida and {Pascual-Granado}, Javier},
        title = "{Discovery and analysis of low-surface-brightness galaxies in the environment of NGC 1052}",
      journal = {\aap},
         year = 2021,
        month = dec,
       volume = {656},
          eid = {A44},
        pages = {A44},
          doi = {10.1051/0004-6361/202142161},
archivePrefix = {arXiv},
       eprint = {2110.09527},
 primaryClass = {astro-ph.GA},
       adsurl = {https://scixplorer.org/abs/2021A&A...656A..44R}
}

@ARTICLE{Roediger_2015,
       author = {{Roediger}, Joel C. and {Courteau}, St{\'e}phane},
        title = "{On the uncertainties of stellar mass estimates via colour measurements}",
      journal = {\mnras},
         year = 2015,
        month = sep,
       volume = {452},
       number = {3},
        pages = {3209-3225},
          doi = {10.1093/mnras/stv1499},
archivePrefix = {arXiv},
       eprint = {1507.03016},
 primaryClass = {astro-ph.GA},
       adsurl = {https://scixplorer.org/abs/2015MNRAS.452.3209R}
}

@ARTICLE{Gray_2023,
       author = {{Gray}, Laurin M. and {Rhode}, Katherine L. and {Leisman}, Lukas and {Mancera Pi{\~n}a}, Pavel E. and {Cannon}, John M. and {Salzer}, John J. and {Gault}, Lexi and {Fuson}, Jackson and {J{\'o}zsa}, Gyula I.~G. and {Adams}, Elizabeth A.~K. and et al.},
        title = "{Catching Tidal Dwarf Galaxies at a Later Evolutionary Stage with ALFALFA}",
      journal = {\aj},
         year = 2023,
        month = may,
       volume = {165},
       number = {5},
          eid = {197},
        pages = {197},
          doi = {10.3847/1538-3881/acc4c6},
archivePrefix = {arXiv},
       eprint = {2304.08552},
 primaryClass = {astro-ph.GA},
       adsurl = {https://scixplorer.org/abs/2023AJ....165..197G}
}

@ARTICLE{Leisman_2021,
       author = {{Leisman}, Lukas and {Rhode}, Katherine L. and {Ball}, Catherine and {Pagel}, Hannah J. and {Cannon}, John M. and {Salzer}, John J. and {Janowiecki}, Steven and {Janesh}, William F. and {J{\'o}zsa}, Gyula I.~G. and {Giovanelli}, Riccardo and et al.},
        title = "{The ALFALFA Almost Dark Galaxy AGC 229101: A 2 Billion Solar Mass H I Cloud with a Very Low Surface Brightness Optical Counterpart}",
      journal = {\aj},
         year = 2021,
        month = dec,
       volume = {162},
       number = {6},
          eid = {274},
        pages = {274},
          doi = {10.3847/1538-3881/ac2a38},
archivePrefix = {arXiv},
       eprint = {2109.12139},
 primaryClass = {astro-ph.GA},
       adsurl = {https://scixplorer.org/abs/2021AJ....162..274L}
}

@ARTICLE{Tang_2025,
       author = {{Tang}, Yimeng and {Romanowsky}, Aaron J. and {van Dokkum}, Pieter G. and {Jarrett}, T.~H. and {Bundy}, Kevin A. and {Buzzo}, Maria Luisa and {Danieli}, Shany and {Gannon}, Jonah S. and {Keim}, Michael A. and {Laine}, Seppo and et al.},
        title = "{Testing the Bullet Dwarf Collision Scenario in the NGC 1052 Group through Morphologies and Stellar Populations}",
      journal = {\apj},
         year = 2025,
        month = jan,
       volume = {978},
       number = {1},
          eid = {21},
        pages = {21},
          doi = {10.3847/1538-4357/ad8cd0},
archivePrefix = {arXiv},
       eprint = {2410.19331},
 primaryClass = {astro-ph.GA},
       adsurl = {https://scixplorer.org/abs/2025ApJ...978...21T}
}

@ARTICLE{Iodice_2017,
       author = {{Iodice}, E. and {Spavone}, M. and {Capaccioli}, M. and {Peletier}, R.~F. and {Richtler}, T. and {Hilker}, M. and {Mieske}, S. and {Limatola}, L. and {Grado}, A. and {Napolitano}, N.~R. and et al.},
        title = "{The Fornax Deep Survey with VST. II. Fornax A: A Two-phase Assembly Caught in the Act}",
      journal = {\apj},
         year = 2017,
        month = apr,
       volume = {839},
       number = {1},
          eid = {21},
        pages = {21},
          doi = {10.3847/1538-4357/aa6846},
archivePrefix = {arXiv},
       eprint = {1703.07989},
 primaryClass = {astro-ph.GA},
       adsurl = {https://scixplorer.org/abs/2017ApJ...839...21I}
}

@ARTICLE{DiCintio_2017,
       author = {{Di Cintio}, Arianna and {Brook}, Chris B. and {Dutton}, Aaron A. and {Macci{\`o}}, Andrea V. and {Obreja}, Aura and {Dekel}, Avishai},
        title = "{NIHAO - XI. Formation of ultra-diffuse galaxies by outflows}",
      journal = {\mnras},
         year = 2017,
        month = mar,
       volume = {466},
       number = {1},
        pages = {L1-L6},
          doi = {10.1093/mnrasl/slw210},
archivePrefix = {arXiv},
       eprint = {1608.01327},
 primaryClass = {astro-ph.GA},
       adsurl = {https://scixplorer.org/abs/2017MNRAS.466L...1D}
}

@ARTICLE{Amorisco_2016,
       author = {{Amorisco}, N.~C. and {Loeb}, A.},
        title = "{Ultradiffuse galaxies: the high-spin tail of the abundant dwarf galaxy population}",
      journal = {\mnras},
         year = 2016,
        month = jun,
       volume = {459},
       number = {1},
        pages = {L51-L55},
          doi = {10.1093/mnrasl/slw055},
archivePrefix = {arXiv},
       eprint = {1603.00463},
 primaryClass = {astro-ph.GA},
       adsurl = {https://scixplorer.org/abs/2016MNRAS.459L..51A}
}

@ARTICLE{Siudek_2024,
       author = {{Siudek}, M. and {Pucha}, R. and {Mezcua}, M. and {Juneau}, S. and {Aguilar}, J. and {Ahlen}, S. and {Brooks}, D. and {Circosta}, C. and {Claybaugh}, T. and {Cole}, S. and et al.},
        title = "{Value-added catalog of physical properties for more than 1.3 million galaxies from the DESI survey}",
      journal = {\aap},
         year = 2024,
        month = nov,
       volume = {691},
          eid = {A308},
        pages = {A308},
          doi = {10.1051/0004-6361/202451761},
archivePrefix = {arXiv},
       eprint = {2409.19066},
 primaryClass = {astro-ph.GA},
       adsurl = {https://scixplorer.org/abs/2024A&A...691A.308S}
}

@ARTICLE{Bautista_2023,
       author = {{Bautista}, Jose Miguel G. and {Koda}, Jin and {Yagi}, Masafumi and {Komiyama}, Yutaka and {Yamanoi}, Hitomi},
        title = "{Ultradiffuse Galaxies (UDGs) with Hyper Suprime-Cam. I. Revised Catalog of Coma Cluster UDGs}",
      journal = {\apjs},
         year = 2023,
        month = jul,
       volume = {267},
       number = {1},
          eid = {10},
        pages = {10},
          doi = {10.3847/1538-4365/acd3e7},
archivePrefix = {arXiv},
       eprint = {2307.07141},
 primaryClass = {astro-ph.GA},
       adsurl = {https://scixplorer.org/abs/2023ApJS..267...10B}
}

@ARTICLE{Leisman_2017,
       author = {{Leisman}, Lukas and {Haynes}, Martha P. and {Janowiecki}, Steven and {Hallenbeck}, Gregory and {J{\'o}zsa}, Gyula and {Giovanelli}, Riccardo and {Adams}, Elizabeth A.~K. and {Bernal Neira}, David and {Cannon}, John M. and {Janesh}, William F. and {Rhode}, Katherine L. and {Salzer}, John J.},
        title = "{(Almost) Dark Galaxies in the ALFALFA Survey: Isolated H I-bearing Ultra-diffuse Galaxies}",
      journal = {\apj},
         year = 2017,
        month = jun,
       volume = {842},
       number = {2},
          eid = {133},
        pages = {133},
          doi = {10.3847/1538-4357/aa7575},
archivePrefix = {arXiv},
       eprint = {1703.05293},
 primaryClass = {astro-ph.GA},
       adsurl = {https://ui.adsabs.harvard.edu/abs/2017ApJ...842..133L}
}

@ARTICLE{Lamarca_2022,
       author = {{La Marca}, Antonio and {Peletier}, Reynier and {Iodice}, Enrichetta and {Paolillo}, Maurizio and {Choque Challapa}, Nelvy and {Venhola}, Aku and {Forbes}, Duncan A. and {Cantiello}, Michele and {Hilker}, Michael and {Rejkuba}, Marina and et al.},
        title = "{Galaxy populations in the Hydra I cluster from the VEGAS survey. I. Optical properties of a large sample of dwarf galaxies}",
      journal = {\aap},
         year = 2022,
        month = mar,
       volume = {659},
          eid = {A92},
        pages = {A92},
          doi = {10.1051/0004-6361/202141901},
archivePrefix = {arXiv},
       eprint = {2112.00711},
 primaryClass = {astro-ph.GA},
       adsurl = {https://scixplorer.org/abs/2022A&A...659A..92L}
}

@ARTICLE{Tang_2026,
       author = {{Tang}, Yimeng and {Romanowsky}, Aaron J. and {Bundy}, Kevin A.},
        title = "{First Distance Measurements to a Galaxy from the Roman Space Telescope: The Fornax Dwarf FCC 25}",
      journal = {arXiv e-prints},
         year = 2026,
        month = dec,
          eid = {arXiv:2612.19237},
        pages = {arXiv:2612.19237},
          doi = {10.48550/arXiv.2612.19237},
archivePrefix = {arXiv},
       eprint = {2612.19237},
 primaryClass = {astro-ph.GA},
       adsurl = {https://scixplorer.org/abs/2026arXiv261219237T}
}

@ARTICLE{Marleau_2021,
       author = {{Marleau}, Francine R. and {Habas}, Rebecca and {Poulain}, M{\'e}lina and {Duc}, Pierre-Alain and {M{\"u}ller}, Oliver and {Lim}, Sungsoon and {Durrell}, Patrick R. and {S{\'a}nchez-Janssen}, Rub{\'e}n and {Paudel}, Sanjaya and {Ahad}, Syeda Lammim and et al.},
        title = "{Ultra diffuse galaxies in the MATLAS low-to-moderate density fields}",
      journal = {\aap},
         year = 2021,
        month = oct,
       volume = {654},
          eid = {A105},
        pages = {A105},
          doi = {10.1051/0004-6361/202141432},
archivePrefix = {arXiv},
       eprint = {2109.13173},
 primaryClass = {astro-ph.GA},
       adsurl = {https://scixplorer.org/abs/2021A&A...654A.105M}
}

@ARTICLE{Cantiello_2020,
       author = {{Cantiello}, Michele and {Venhola}, Aku and {Grado}, Aniello and {Paolillo}, Maurizio and {D'Abrusco}, Raffaele and {Raimondo}, Gabriella and {Quintini}, Massimo and {Hilker}, Michael and {Mieske}, Steffen and {Tortora}, Crescenzo and et al.},
        title = "{The Fornax Deep Survey with VST. IX. Catalog of sources in the FDS area with an example study for globular clusters and background galaxies}",
      journal = {\aap},
         year = 2020,
        month = jul,
       volume = {639},
          eid = {A136},
        pages = {A136},
          doi = {10.1051/0004-6361/202038137},
archivePrefix = {arXiv},
       eprint = {2005.12085},
 primaryClass = {astro-ph.GA},
       adsurl = {https://scixplorer.org/abs/2020A&A...639A.136C}
}

@ARTICLE{Burkert_2020,
       author = {{Burkert}, Andreas and {Forbes}, Duncan A.},
        title = "{High-precision Dark Halo Virial Masses from Globular Cluster Numbers: Implications for Globular Cluster Formation and Galaxy Assembly}",
      journal = {\aj},
         year = 2020,
        month = feb,
       volume = {159},
       number = {2},
          eid = {56},
        pages = {56},
          doi = {10.3847/1538-3881/ab5b0e},
archivePrefix = {arXiv},
       eprint = {1901.00900},
 primaryClass = {astro-ph.GA},
       adsurl = {https://scixplorer.org/abs/2020AJ....159...56B}
}

@ARTICLE{Read_2017,
       author = {{Read}, J.~I. and {Iorio}, G. and {Agertz}, O. and {Fraternali}, F.},
        title = "{The stellar mass-halo mass relation of isolated field dwarfs: a critical test of {\ensuremath{\Lambda}}CDM at the edge of galaxy formation}",
      journal = {\mnras},
         year = 2017,
        month = may,
       volume = {467},
       number = {2},
        pages = {2019-2038},
          doi = {10.1093/mnras/stx147},
archivePrefix = {arXiv},
       eprint = {1607.03127},
 primaryClass = {astro-ph.GA},
       adsurl = {https://scixplorer.org/abs/2017MNRAS.467.2019R}
}

@ARTICLE{Forbes_2018,
       author = {{Forbes}, Duncan A. and {Read}, Justin I. and {Gieles}, Mark and {Collins}, Michelle L.~M.},
        title = "{Extending the globular cluster system-halo mass relation to the lowest galaxy masses}",
      journal = {\mnras},
         year = 2018,
        month = dec,
       volume = {481},
       number = {4},
        pages = {5592-5605},
          doi = {10.1093/mnras/sty2584},
archivePrefix = {arXiv},
       eprint = {1809.07831},
 primaryClass = {astro-ph.GA},
       adsurl = {https://scixplorer.org/abs/2018MNRAS.481.5592F}
}

@ARTICLE{Forbes_2024,
       author = {{Forbes}, Duncan A. and {Gannon}, Jonah},
        title = "{Do ultra diffuse galaxies with rich globular clusters systems have overly massive haloes?}",
      journal = {\mnras},
         year = 2024,
        month = feb,
       volume = {528},
       number = {1},
        pages = {608-619},
          doi = {10.1093/mnras/stad4004},
archivePrefix = {arXiv},
       eprint = {2401.07388},
 primaryClass = {astro-ph.GA},
       adsurl = {https://scixplorer.org/abs/2024MNRAS.528..608F}
}

@ARTICLE{Shen_2021,
       author = {{Shen}, Zili and {Danieli}, Shany and {van Dokkum}, Pieter and {Abraham}, Roberto and {Brodie}, Jean P. and {Conroy}, Charlie and {Dolphin}, Andrew E. and {Romanowsky}, Aaron J. and {Kruijssen}, J.~M. Diederik and {Dutta Chowdhury}, Dhruba},
        title = "{A Tip of the Red Giant Branch Distance of 22.1 {\ensuremath{\pm}} 1.2 Mpc to the Dark Matter Deficient Galaxy NGC 1052-DF2 from 40 Orbits of Hubble Space Telescope Imaging}",
      journal = {\apjl},
         year = 2021,
        month = jun,
       volume = {914},
       number = {1},
          eid = {L12},
        pages = {L12},
          doi = {10.3847/2041-8213/ac0335},
archivePrefix = {arXiv},
       eprint = {2104.03319},
 primaryClass = {astro-ph.GA},
       adsurl = {https://scixplorer.org/abs/2021ApJ...914L..12S}
}

@ARTICLE{Greco_2021,
       author = {{Greco}, Johnny P. and {van Dokkum}, Pieter and {Danieli}, Shany and {Carlsten}, Scott G. and {Conroy}, Charlie},
        title = "{Measuring Distances to Low-luminosity Galaxies Using Surface Brightness Fluctuations}",
      journal = {\apj},
         year = 2021,
        month = feb,
       volume = {908},
       number = {1},
          eid = {24},
        pages = {24},
          doi = {10.3847/1538-4357/abd030},
archivePrefix = {arXiv},
       eprint = {2004.07273},
 primaryClass = {astro-ph.GA},
       adsurl = {https://scixplorer.org/abs/2021ApJ...908...24G}
}

@software{Bradley_2020,
       author = {{Bradley}, Larry and {Sip{\H{o}}cz}, Brigitta and {Robitaille}, Thomas and {Tollerud}, Erik and {Vin{\'\i}cius}, Z{\'e} and {Deil}, Christoph and {Barbary}, Kyle and {Wilson}, Tom J and {Busko}, Ivo and {G{\"u}nther}, Hans Moritz and et al.},
        title = "{astropy/photutils: 1.0.0}",
         year = 2020,
        month = sep,
          eid = {10.5281/zenodo.4044744},
          doi = {10.5281/zenodo.4044744},
      version = {1.0.0},
    publisher = {Zenodo},
       adsurl = {https://scixplorer.org/abs/2020zndo...4044744B}
}

@ARTICLE{Ji_2021,
       author = {{Ji}, Alexander P. and {Koposov}, Sergey E. and {Li}, Ting S. and {Erkal}, Denis and {Pace}, Andrew B. and {Simon}, Joshua D. and {Belokurov}, Vasily and {Cullinane}, Lara R. and {Da Costa}, Gary S. and {Kuehn}, Kyler and et al.},
        title = "{Kinematics of Antlia 2 and Crater 2 from the Southern Stellar Stream Spectroscopic Survey (S$^{5}$)}",
      journal = {\apj},
         year = 2021,
        month = nov,
       volume = {921},
       number = {1},
          eid = {32},
        pages = {32},
          doi = {10.3847/1538-4357/ac1869},
archivePrefix = {arXiv},
       eprint = {2106.12656},
 primaryClass = {astro-ph.GA},
       adsurl = {https://scixplorer.org/abs/2021ApJ...921...32J}
}

@ARTICLE{Roman_2021b,
       author = {{Rom{\'a}n}, Javier and {Jones}, Michael G. and {Montes}, Mireia and {Verdes-Montenegro}, Lourdes and {Garrido}, Juli{\'a}n and {S{\'a}nchez}, Susana},
        title = "{A diffuse tidal dwarf galaxy destined to fade out as a ``dark galaxy''}",
      journal = {\aap},
         year = 2021,
        month = may,
       volume = {649},
          eid = {L14},
        pages = {L14},
          doi = {10.1051/0004-6361/202141001},
archivePrefix = {arXiv},
       eprint = {2105.01662},
 primaryClass = {astro-ph.GA},
       adsurl = {https://scixplorer.org/abs/2021A&A...649L..14R}
}

@ARTICLE{Carleton_2019,
       author = {{Carleton}, Timothy and {Errani}, Rapha{\"e}l and {Cooper}, Michael and {Kaplinghat}, Manoj and {Pe{\~n}arrubia}, Jorge and {Guo}, Yicheng},
        title = "{The formation of ultra-diffuse galaxies in cored dark matter haloes through tidal stripping and heating}",
      journal = {\mnras},
         year = 2019,
        month = may,
       volume = {485},
       number = {1},
        pages = {382-395},
          doi = {10.1093/mnras/stz383},
archivePrefix = {arXiv},
       eprint = {1805.06896},
 primaryClass = {astro-ph.GA},
       adsurl = {https://scixplorer.org/abs/2019MNRAS.485..382C}
}

@ARTICLE{Duc_1998,
       author = {{Duc}, P.-A. and {Mirabel}, I.~F.},
        title = "{Young tidal dwarf galaxies around the gas-rich disturbed lenticular NGC 5291}",
      journal = {\aap},
         year = 1998,
        month = may,
       volume = {333},
        pages = {813-826},
       adsurl = {https://scixplorer.org/abs/1998A&A...333..813D}
}

@ARTICLE{Fahrion_2025,
       author = {{Fahrion}, K. and {Beasley}, M.~A. and {Gvozdenko}, A. and {Guerra Arencibia}, S. and {Jerabkova}, T. and {Fensch}, J. and {Emsellem}, E.},
        title = "{Revisiting the globular clusters of NGC 1052-DF2}",
      journal = {\aap},
         year = 2025,
        month = may,
       volume = {697},
          eid = {A145},
        pages = {A145},
          doi = {10.1051/0004-6361/202452454},
archivePrefix = {arXiv},
       eprint = {2503.03404},
 primaryClass = {astro-ph.GA},
       adsurl = {https://scixplorer.org/abs/2025A&A...697A.145F}
}

@ARTICLE{Kirby_2013,
       author = {{Kirby}, Evan N. and {Cohen}, Judith G. and {Guhathakurta}, Puragra and {Cheng}, Lucy and {Bullock}, James S. and {Gallazzi}, Anna},
        title = "{The Universal Stellar Mass-Stellar Metallicity Relation for Dwarf Galaxies}",
      journal = {\apj},
         year = 2013,
        month = dec,
       volume = {779},
       number = {2},
          eid = {102},
        pages = {102},
          doi = {10.1088/0004-637X/779/2/102},
archivePrefix = {arXiv},
       eprint = {1310.0814},
 primaryClass = {astro-ph.GA},
       adsurl = {https://scixplorer.org/abs/2013ApJ...779..102K}
}

@ARTICLE{Chabrier03,
       author = {{Chabrier}, Gilles},
        title = "{Galactic Stellar and Substellar Initial Mass Function}",
      journal = {\pasp},
         year = 2003,
        month = jul,
       volume = {115},
       number = {809},
        pages = {763-795},
          doi = {10.1086/376392},
archivePrefix = {arXiv},
       eprint = {astro-ph/0304382},
 primaryClass = {astro-ph},
       adsurl = {https://scixplorer.org/abs/2003PASP..115..763C}
}

\begin{appendix}
\nolinenumbers

\onecolumn
\section{Low-surface-brightness galaxies in the Fornax A field}
\label{app:other_sources}
\begin{figure}[h]
\centering
\includegraphics[width=0.85\textwidth]{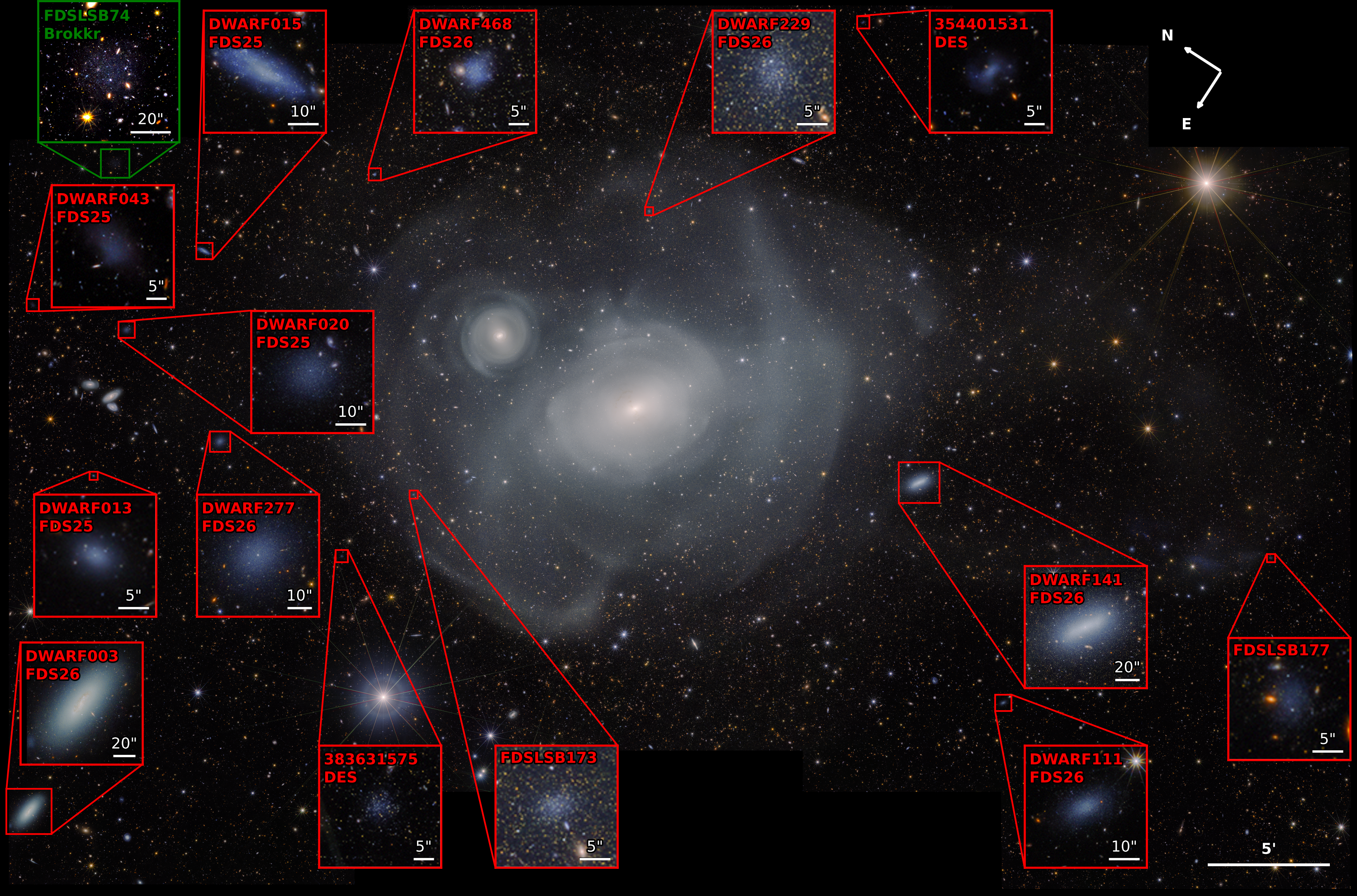}
\caption{Roman RGB mosaic of the Fornax A field centred on NGC 1316, constructed using the F213, F146, and F062 filters as the red, green, and blue channels, respectively. The boxes indicate the positions of selected objects and are connected to enlarged RGB cutouts. The green box in upper left corner presents the Brokkr.}
\label{fig:mosaic}
\end{figure}

Figure \ref{fig:mosaic} shows the Roman RGB mosaic of the Fornax A field, together with enlarged cutouts of the identified LSBG candidates. Source identifiers beginning with FDS or FDSLSB are identified in \citet{Venhola_2018, Venhola_2022}, while those beginning with DES are found in \citet{Tanoglidis_2021, Thuruthipilly_2024}. Two DES candidates (383097924 and 383109332) exhibit spiral-like morphologies and are excluded from the structural analysis. Table~\ref{tab:final} lists the structural and photometric properties of the remaining candidates, omitting unreliable measurements.

\begin{table}[h]
\centering
\caption{Positions, structural parameters, magnitudes and sizes of the sample from the GALFITM fits.}
\label{tab:final}
\resizebox{\textwidth}{!}{%
\begin{tabular}{@{}ll*{13}{c}@{}}
\hline\hline
Name & RA, Dec & $n$ & $q$ & PA & $g$ & $r$ & $i$ & F062 & F146 & F158 & F213 & $a_{{\rm e}}$ & $a_{{\rm e}\rm F062}$ & $\bar{\mu}_{{\rm e},r}$ \\
 & [deg] & & & [deg] & \multicolumn{7}{c}{[mag]} & [$''$] & [$''$] & [mag\,arcsec$^{-2}$] \\
\hline
FDS25\_DWARF043 & 50.8787 $-$36.8254 & 0.81 (--) & 0.65 (--) & 161 (--) & 20.71 & 20.15 & 19.41 & -- & -- & -- & -- & 6.55 & -- & 25.76 \\
FDS25\_DWARF013 & 50.9728 $-$36.9231 & 1.71 (1.29) & 0.71 (0.71) & 6 (9) & 20.29 & 19.88 & 19.36 & 19.91 & 19.35 & 19.24 & 19.43 & 3.18 & 2.96 & 24.02 \\
FDS25\_DWARF020 & 50.8530 $-$36.8882 & 0.79 (0.83) & 0.83 (0.82) & 55 (52) & 18.83 & 18.35 & 17.93 & 18.36 & 17.82 & 17.72 & 18.03 & 7.54 & 7.53 & 24.53 \\
FDS26\_DWARF277 & 50.8899 $-$36.9829 & 1.58 (--) & 0.82 (--) & 70 (--) & 17.55 & 16.96 & 16.62 & -- & -- & -- & -- & 11.53 & -- & 24.06 \\
FDS26\_DWARF468 & 50.6272 $-$36.9724 & 0.70 (0.60) & 0.94 (0.94) & 9 (32) & 19.25 & 19.10 & 18.98 & 19.20 & 19.01 & 18.94 & 19.14 & 2.36 & 2.29 & 22.90 \\
FDSLSB173 & 50.8382 $-$37.1132 & 1.15 (--) & 0.84 (--) & 49 (--) & 21.15 & 20.61 & 19.76 & -- & -- & -- & -- & 3.32 & -- & 25.02 \\
FDS26\_DWARF229 & 50.5258 $-$37.1427 & 1.28 (--) & 0.73 (--) & 126 (--) & 20.11 & 19.30 & 19.59 & -- & -- & -- & -- & 7.90 & -- & 25.44 \\
FDSLSB177 & 50.4839 $-$37.6263 & 0.81 (0.71) & 0.92 (0.84) & 144 (142) & 20.95 & 20.50 & 20.13 & 20.79 & 20.20 & 20.07 & 20.30 & 3.44 & 2.95 & 25.09 \\
FDS25\_DWARF015 & 50.7609 $-$36.9035 & 0.85 (0.90) & 0.29 (0.30) & 3 (3) & 17.04 & 16.91 & 16.77 & 16.94 & 16.78 & 16.71 & 17.00 & 9.67 & 9.45 & 22.50 \\
FDS26\_DWARF003 & 51.2432 $-$37.0096 & 1.21 (1.18) & 0.37 (0.35) & 86 (86) & 14.01 & 13.36 & 13.00 & 13.48 & 12.65 & 12.50 & 12.73 & 17.91 & 17.37 & 20.55 \\
FDS26\_DWARF111 & 50.7136 $-$37.5272 & 1.10 (--) & 0.59 (--) & 56 (--) & 19.09 & 18.54 & 18.28 & -- & -- & -- & -- & 5.50 & -- & 23.67 \\
FDS26\_DWARF141 & 50.5945 $-$37.3976 & 1.02 (1.01) & 0.44 (0.44) & 58 (58) & 15.20 & 14.60 & 14.30 & 14.69 & 14.07 & 13.93 & 14.20 & 16.11 & 15.57 & 21.74 \\
DES\_354401531 & 50.2906 $-$37.1943 & 1.45 (1.31) & 0.62 (0.58) & 71 (74) & 20.24 & 20.07 & 19.75 & 20.08 & 19.79 & 19.70 & 19.99 & 4.17 & 3.91 & 24.65 \\
DES\_383631575 & 50.9158 $-$37.0949 & 0.93 (0.69) & 0.82 (0.95) & 77 (58) & 21.31 & 20.81 & 20.80 & 21.11 & 20.58 & 20.45 & 20.83 & 4.18 & 3.05 & 25.69 \\
\hline
\end{tabular}}
\tablefoot{Coordinates are given in the J2000 reference system. Source identifiers follow the original FDS and DES catalogues. The S\'ersic index ($n$), axis ratio ($q$), and position angle (PA) are from the FDS fits, with Roman values in parentheses. Dashes indicate unavailable or unreliable measurements. Magnitudes are corrected for Galactic extinction. $a_{\rm e}$ denotes the semi-major-axis effective radius, and $\bar{\mu}_{{\rm e},r}$ is the mean $r$-band surface brightness within the circularised effective radius.}
\end{table}

\twocolumn
\nolinenumbers


\section{Details of the photometric analysis}
\label{app:photometry}

\subsection{Background subtraction and source masking}

To improve the sky background estimation, we construct $3'\times3'$ mosaics centred on Brokkr by reprojecting and combining overlapping Roman tiles. We identify sources using MTO on a detection image obtained by coadding the signal-to-noise maps of the four Roman bands (F062, F146, F158, and F213).
For each band, we model the sky background using a first-order two-dimensional polynomial to account for the constant sky level and spatial gradients. The model is fitted to the unmasked pixels using iterative $3\sigma$ clipping and subsequently subtracted from the image.

For further analysis, we extract $90''\times90''$ cutouts and manually refine the segmentation masks to unmask Brokkr while retaining the masks of contaminating sources. Compact sources projected onto Brokkr are individually masked using smaller circular masks. The masks for the FDS images are obtained by reprojecting the Roman masks onto the pixel grid of each FDS band.

\subsection{Structural measurements}
\label{app:galfitm}

\begin{figure}[h]
    \centering
    \includegraphics[width=0.9\linewidth]{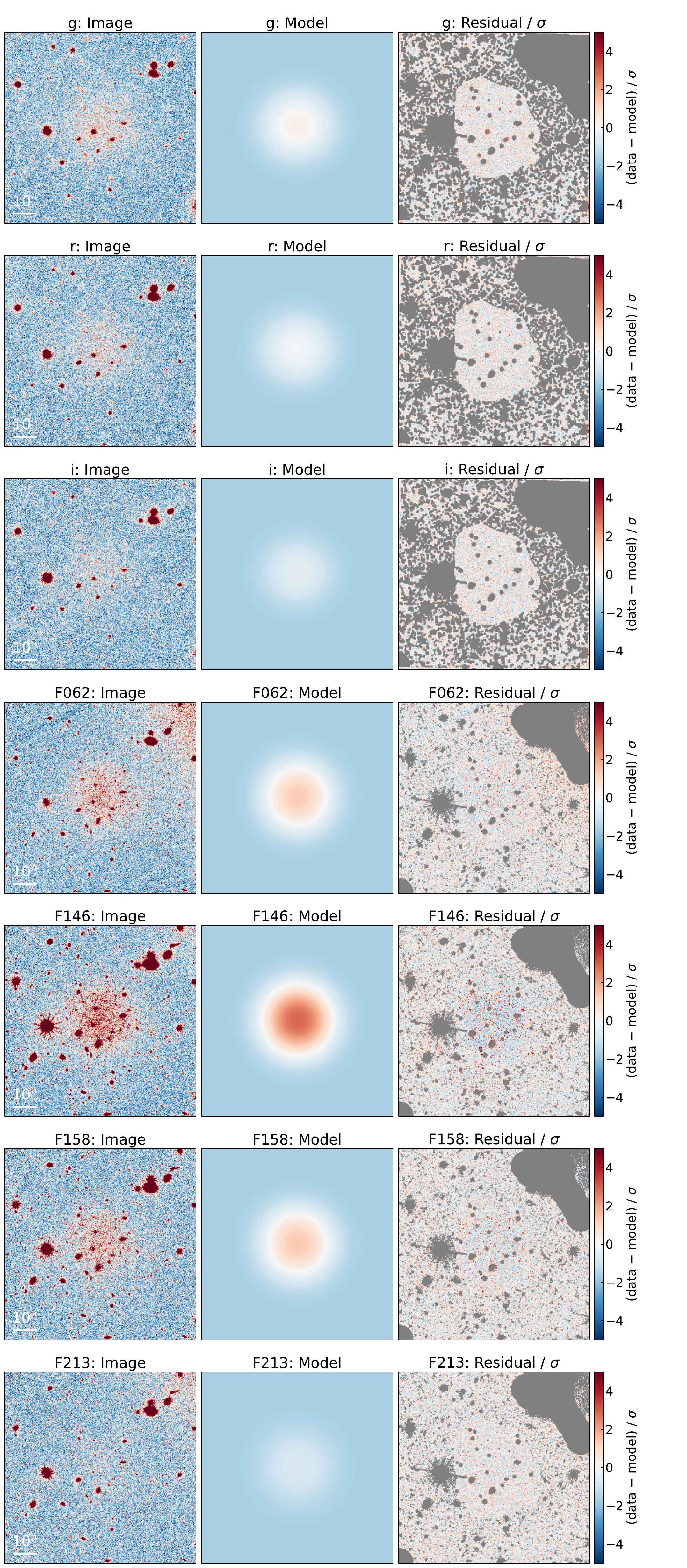}
    \caption{Single-component S\'ersic fits of Brokkr in the three FDS ($g$, $r$, and $i$) and four Roman (F062, F146, F158, and F213) bands. From left to right: original image, best-fitting model, and residual normalised by the per-pixel uncertainty, $(\mathrm{data}-\mathrm{model})/\sigma$. Masked pixels in the residual images are shown in grey. Each panel covers $90''\times90''$.}
    \label{fig:galfitm_fits}
\end{figure}

Figure~\ref{fig:galfitm_fits} shows the single-component S\'ersic models obtained with \texttt{galfitm} in all three FDS and four Roman bands, together with the original images and residuals normalised by the per-pixel uncertainties. The two independent multi-band fits yield consistent S\'ersic indices ($n=0.44$ and 0.42, respectively) and circularised effective radii in the FDS $r$ and Roman F062 bands ($R_{\rm e}\simeq1.2$~kpc).

\subsection{PSF matching, aperture photometry, and surface brightness profiles}
\label{app:sb_profiles}

We construct empirical point-spread functions (PSFs) for all seven photometric bands from isolated, unsaturated stars using the \texttt{EPSFBuilder} class of \texttt{photutils} \citep{Bradley_2020}. The measured PSF full widths at half maximum (FWHMs) are $1\farcs00$, $0\farcs80$, and $0\farcs85$ in the FDS $g$, $r$, and $i$ bands, respectively, and range from $0\farcs17$ to $0\farcs20$ in the Roman bands. Before performing aperture photometry, all images are convolved to match the broadest PSF, corresponding to the FDS $g$ band.

Photometric uncertainties are estimated from background root-mean-square (RMS) maps generated using the \texttt{Background2D} class of \texttt{photutils} with $10''\times10''$ boxes. Flux measurements with a signal-to-noise ratio below three are treated as non-detections, and the corresponding $3\sigma$ upper limits are used in the SED fitting.

\begin{figure}[h]
    \centering
    \includegraphics[width=0.9\linewidth]{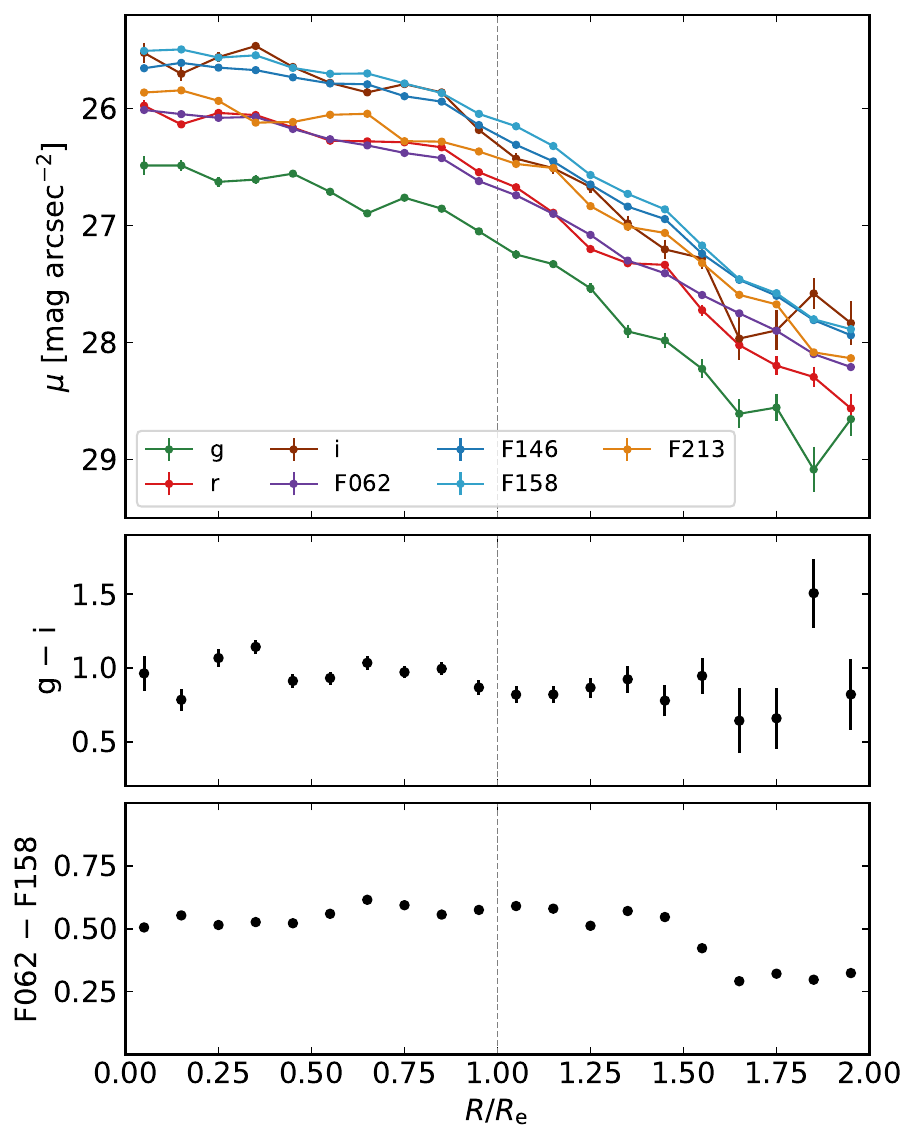}
    \caption{Surface brightness and colour profiles of Brokkr. \textit{Top:} Surface brightness profiles in the FDS ($g$, $r$, and $i$) and Roman (F062, F146, F158, and F213) bands. \textit{Middle:} $g-i$ colour profile. \textit{Bottom:} $\mathrm{F062}-\mathrm{F158}$ colour profile. The vertical dashed line marks $R_{\rm e}$. Only points with a signal-to-noise ratio above three are shown, and the error bars include the statistical uncertainties only.}
    \label{fig:sb_profiles}
\end{figure}

We measure the surface brightness profiles in all seven bands from the PSF-matched images, using elliptical annuli with a width of $0.1\,R_{\rm e}$ and the same geometry in all bands, taken from the \texttt{galfitm} fit. The profiles, corrected for Galactic extinction, are shown out to $2\,R_{\rm e}$ in Fig.~\ref{fig:sb_profiles}. The $g-i$ colour changes mildly, from a mean of 0.98 within $R_{\rm e}$ to 0.85 between $R_{\rm e}$ and $2\,R_{\rm e}$. The $\mathrm{F062}-\mathrm{F158}$ colour stays close to 0.55 out to about $1.5\,R_{\rm e}$ and drops to about 0.3 further out, where the profiles are more sensitive to the sky subtraction.

\subsection{SED fitting and metallicity dependence}
\label{app:CIGALE}

We estimate both the integrated stellar mass and the stellar mass within individual elliptical annuli by fitting the spectral energy distributions (SEDs) using the Code Investigating GALaxy Emission \citep[CIGALE, version 2025.0;][]{Boquien20}. We adopt the stellar population models of \citet{BC03}, an exponentially declining star formation history, and a \citet{Chabrier03} initial mass function. We neglect dust attenuation, motivated by the low attenuation ($A_V<0.1$\,mag) reported for the majority of low-surface-brightness galaxies \citep{Junais23}.

To limit systematic uncertainties associated with parameter degeneracies, we vary only the stellar population age at each fixed metallicity. We consider 50 linearly spaced ages between 0.5 and 13 Gyr, fix the e-folding timescale of the star formation history to $\tau=500$~Myr, and do not include a secondary burst.

In the absence of an independent metallicity estimate, we adopt a reference metallicity of $Z=0.0004$, motivated by the expected scaling relation \citep{Kirby_2013}. To assess the systematic uncertainties associated with this choice, we repeat the SED fitting for two additional metallicities ($Z=0.004$ and 0.008). The $\chi^2$ is lowest for $Z=0.004$ (3.0, compared with 5.0 for $Z=0.0004$ and 5.7 for $Z=0.008$), but broad-band photometry cannot constrain the metallicity reliably owing to the age--metallicity degeneracy.

\begin{figure}[h]
    \centering
    \includegraphics[width=\linewidth]{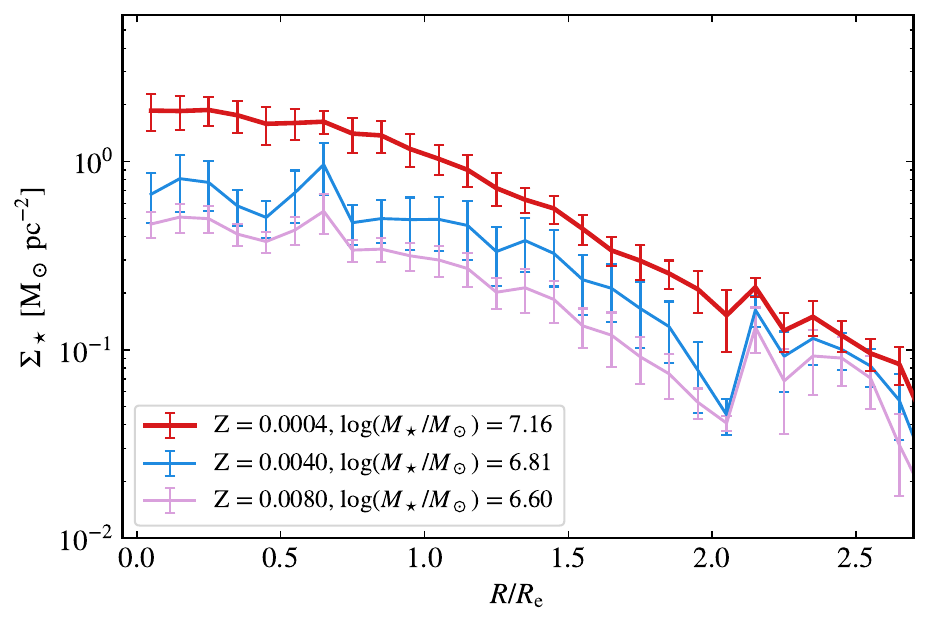}
    \caption{Radial stellar mass surface density profiles of Brokkr obtained assuming three different stellar metallicities. The corresponding stellar masses enclosed within $2R_{\rm e}$ are also indicated.}
    \label{fig:z_influence}
\end{figure}

Figure~\ref{fig:z_influence} shows the resulting radial stellar mass surface density profiles. The relatively flat inner profile of Brokkr is recovered for all three metallicities, indicating that its shape is robust against the adopted metallicity within the tested models. However, the stellar mass enclosed within $2R_{\rm e}$ varies by up to $\sim0.6$ dex.

\section{Globular cluster candidates}
\label{app:gc}
\begin{figure}[h]
\centering
\includegraphics[width=\columnwidth]{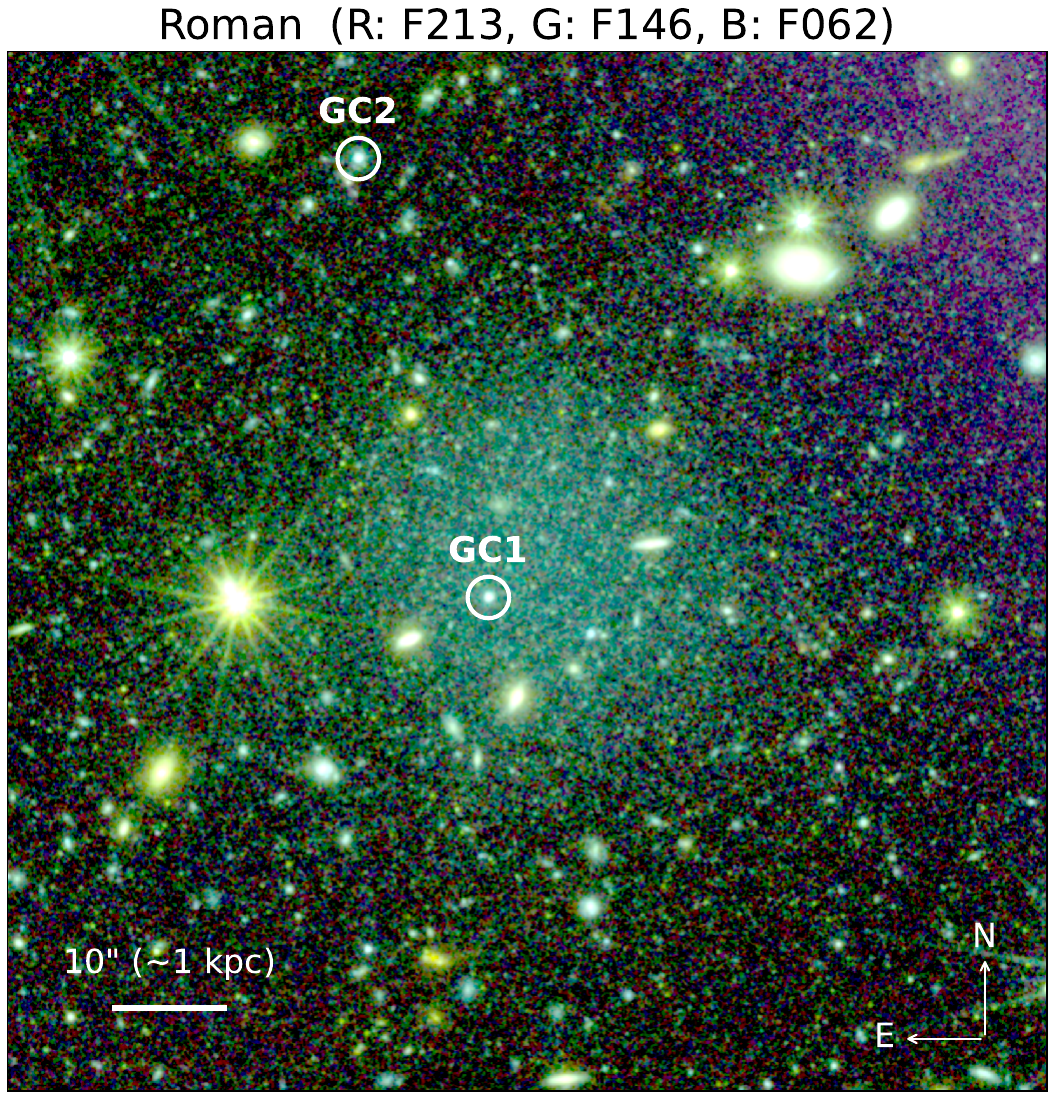}
\caption{Globular cluster candidates around Brokkr. Roman colour composite (F213, F146, and F062 as red, green, and blue). The solid circles mark GC1 and GC2.}
\label{fig:gc_candidates}
\end{figure}

We searched for GC candidates among the compact sources in the Roman F062 image, using FDS $gri$ photometry and the selection criteria of \citet{Cantiello_2020} on magnitude, colour, concentration, size, and elongation. We also required the sources to be compact in F062. Two sources satisfy all the criteria (Table~\ref{tab:gc_candidates} and Fig.~\ref{fig:gc_candidates}).

\begin{table}[h]
\caption{Selection criteria and measured values of the two GC candidates.}
\label{tab:gc_candidates}
\centering
\begin{tabular}{l c c c}
\hline\hline
Parameter & Criterion & GC1 & GC2 \\
\hline
$g$ (mag) & 21 -- 24.5 & 22.80 & 22.99 \\
$g-r$ (mag) & 0.25 -- 1.1 & 0.53 & 0.57 \\
$g-i$ (mag) & 0.5 -- 1.4 & 0.79 & 0.75 \\
$\sigma_{g-i}$ (mag) & $\leq 0.15$ & 0.05 & 0.07 \\
Concentration index & 0.90 -- 1.17 & 0.94 & 0.98 \\
FWHM$_r$ (arcsec) & 0.61 -- 1.26 & 0.92 & 0.94 \\
Elongation$_r$ ($a/b$) & $\leq 1.3$ & 1.06 & 1.03 \\
FWHM$_{\rm F062}$ (arcsec) & $< 0.27$ & 0.20 & 0.23 \\
Elongation$_{\rm F062}$ ($a/b$) & $< 1.3$ & 1.05 & 1.04 \\
\hline
\end{tabular}
\tablefoot{Magnitudes and colours are corrected for Galactic extinction.
$\sigma_{g-i}$ includes only the photometric noise. The concentration index is
normalised to that of stars. The elongation is the ratio of the major to the
minor axis, $a/b$. The FWHM$_{\rm F062}$ limit is 1.5 times the FWHM of the
F062 PSF ($0\farcs178$, Gaussian fit).}
\end{table}

GC1 lies 4~arcsec from the galaxy centre and GC2 39~arcsec (about $3\,R_{\rm e}$) from it. Both are slightly broader in F062 than the reference stars, which have a FWHM of 0.17~arcsec. A third source, at 35~arcsec, with $g=23.81$, $g-r=0.41$, and $g-i=0.74$, satisfies all criteria except the concentration index (0.88, below the limit of 0.90), and we do not count it as a candidate. We convert the magnitudes to the $V$ band using $V=g-0.58\,(g-r)-0.004$\footnote{\url{https://www.sdss4.org/dr16/algorithms/sdssubvritransform/}}, which gives $M_V=-9.0$ and $-8.8$ for GC1 and GC2 at 20~Mpc. We cannot rule out foreground stars, compact background galaxies, or GCs belonging to NGC~1316.
\section{Surface brightness fluctuations}
\label{app:sbf}
We measure the SBF in an annulus of $0.3$--$1\,R_{\rm e}$, broadly following the method of \citet{Tang_2026}. We subtract the S\'ersic model and a residual sky plane, and divide the result by the square root of the model. Unlike \citet{Tang_2026}, we mask only sources brighter than 26.3 and 26.1~mag in F146 and F158, respectively, to avoid removing the red giants of Brokkr that produce the fluctuations. We fit the power spectrum over $k=0.05$--$0.30~{\rm pix}^{-1}$, using blank sky regions to estimate the noise, and obtain $\bar{m}_{\rm F146}=28.84\pm0.13$ and $\bar{m}_{\rm F158}=28.59\pm0.16$~mag.

The F158 calibration is based on the models of \citet{Greco_2021}, including the zero-point correction of \citet{Tang_2026}. F146 is not tabulated by \citet{Greco_2021}. We therefore start from the value of \citet{Tang_2026} and apply the mean age and metallicity dependence of the $Y$, $J$, and $H$ bands, so this calibration should be regarded as approximate. For each metallicity, we evaluate the calibration at the corresponding age from the SED fit. These are 9.8~Gyr at $[{\rm Fe/H}]=-1.7$ ($Z=0.0004$), 3.1~Gyr at $[{\rm Fe/H}]=-0.7$ ($Z=0.004$), and 1.6~Gyr at $[{\rm Fe/H}]=-0.4$ ($Z=0.008$), giving distances of $19.3\pm1.8$, $25.0\pm3.2$, and $31.6\pm3.1$~Mpc, respectively.
\begin{figure}[h]
  \centering
  \includegraphics[width=\columnwidth]{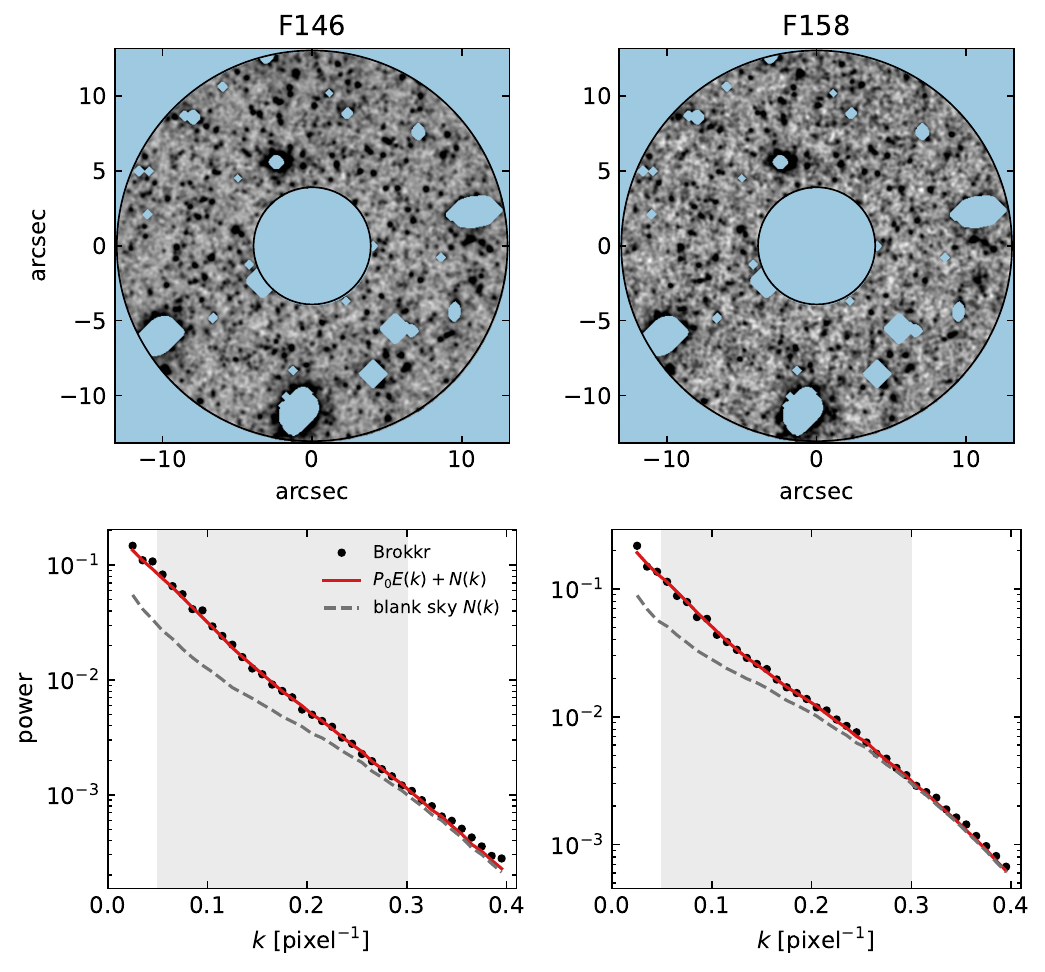}
  \caption{Surface brightness fluctuations of Brokkr in F146 (left) and F158
  (right). Top: residuals after subtracting the S\'ersic model, within the
  annulus of $0.3$--$1\,R_{\rm e}$ (circles), smoothed for display. Blue regions
  are excluded from the measurement. Bottom: azimuthally averaged power spectra
  of the residuals normalised by the square root of the model (black points),
  the best-fit $P_0E(k)+N(k)$ (red), and the noise $N(k)$ measured in blank sky
  regions (dashed). Here $E(k)$ is the power spectrum of the PSF convolved with
  that of the mask, and the shaded area marks the fitted range.}
  \label{fig:sbf}
\end{figure}
\end{appendix}

\end{document}